\documentclass{article}
\usepackage[margin=1in]{geometry} 

\usepackage{graphicx} 
\usepackage{xcolor}
\usepackage{array}
\usepackage{amsmath}
\usepackage[hidelinks]{hyperref} 
\usepackage{caption}
\usepackage{subcaption}
\usepackage{booktabs}
\usepackage{amssymb}
\usepackage{tablefootnote}
\usepackage{makecell}
\usepackage{tikz}
\usepackage{mathtools}
\usepackage{authblk}
\usepackage{float}
\usepackage{multirow}

\DeclareMathOperator{\Tr}{Tr}

\title{Multiscalar theories: RG algebras, polyhedra of scalings, and tensor invariant positivity}

\author{Nadia Flodgren}
\author{Reiko Toriumi}

\affil{Okinawa Institute of Science and Technology (OIST),
Okinawa, Japan\\
\texttt{\href{mailto:nadia.flodgren@oist.jp}{nadia.flodgren@oist.jp}},
\texttt{\href{mailto:reiko.toriumi@oist.jp}{reiko.toriumi@oist.jp}}}

\date{\today}

\begin{document}

\maketitle

\begin{abstract}
We investigate three aspects of quartic and sextic bosonic $O(N)^3$-symmetric order-3 tensor field theories: the algebraic structure of their renormalization group (RG) flows, their large-$N$ scalings and associated fixed points, and the boundedness of their interaction potentials. First, we show that the leading loop-order RG flow of multiscalar $\phi^6$ theory admits a description in terms of a non-associative algebra, analogous to that of multiscalar $\phi^4$ theory. 
We systematically determine the set of scalings for which the leading loop-order beta functions remain finite at large $N$ by deriving linear inequalities that define a polyhedron in the space of scaling exponents. By exploring the vertices of this polyhedron away from the conventional optimal scaling \cite{Carrozza:2015adg}, we identify new large-$N$ limits and non-Gaussian fixed points in both the quartic and sextic tensor models. Finally, we investigate the boundedness of the interaction potentials by analyzing the sign properties of the individual invariants, with particular emphasis on the eight invariants of the sextic tensor model.
\end{abstract}

\newpage 
\tableofcontents 
\newpage

\section{Introduction} \label{sec:intro}

The large-$N$ limit provides a useful simplification of models in statistical physics and quantum field theory (QFT). It enables a systematic expansion in the small parameter $1/N$ around $N=\infty$, where $N$ is typically associated with an internal symmetry group such as $SU(N)$. The large-$N$ limit is an important tool in theoretical physics, for instance, it plays a crucial role in the AdS/CFT correspondence, provides a non-perturbative tool for studying quantum chromodynamics with applications at $N=3$ \cite{HOOFT1974461}, and underlies the random matrix model formulation of two-dimensional quantum gravity \cite{DiFrancesco:1993cyw}. To take the large-$N$ limit in QFT, one must rescale the couplings with $N$ such that observables remain well-behaved as $N \rightarrow \infty$. We refer to the exponents of $N$ appearing in these rescalings as 
\textbf{scaling exponents}.

In an order-$r$ tensor model\footnote{In the older literature of tensor models, the number of indices of the tensor is often called the rank, e.g. $\phi_{abc}$ is a rank-3 tensor, however, more precisely in mathematics, this is called the order. Therefore, in our paper, we use the terminology ``order" to refer to the number of indices of a tensor.} with $O(N)^r$ symmetry, each of the $r$ tensor indices is associated with a distinct color in the graphical representation of the Feynman diagrams. The colored edges represent the contractions of the corresponding indices. The factors of $N$ arise from summing over the contractions of the indices. 

Matrix models correspond to $r=2$, for which the 3-colored graph representation of Feynman diagrams can equivalently be expressed in terms of ribbon graphs. In this case, the counting of closed index loops, is related to the topology of the surfaces associated with the ribbon graphs. This is the origin of the commonly used 't Hooft scaling, for which the scaling exponents of an interaction invariant are determined by the number of traces of the invariant \cite{HOOFT1974461}. 

For higher-order tensor models, there is no equally canonical choice of large-$N$ scaling. For order-3 tensor models, a commonly used choice is the so-called \textbf{optimal scaling} defined by Carrozza and Tanasa \cite{Carrozza:2015adg}. While the concept of optimal scaling is generalizable to some higher-order tensor models, the diagrammatic approach to determining the optimal scaling becomes more complicated \cite{Jepsen:2023pzm}. 

Ultimately, large-$N$ scalings are constrained by requiring well-behaved observables and renormalization group (RG) flow equations as $N \rightarrow \infty$. Within these constraints, there is freedom in the choice of scaling. In this paper, we investigate the constraints on the scaling exponents imposed by RG equations, focusing on order-3 tensor models in particular.   

Before examining the RG flow constraints on the scaling exponents, it is useful to review the diagrammatic derivation of the optimal scaling for order-3 tensor models in \cite{Carrozza:2015adg}. The optimal scaling guarantees that the $N$-degree of the Feynman amplitude is uniformly bounded from above, such that a $1/N$ expansion exists. It is derived by considering the amplitude $\mathcal{A}_{\mathcal{G}}$ of a generic connected vacuum Feynman diagram $\mathcal{G}$. 
Following \cite{Carrozza:2015adg}, we consider an order-3 tensor model with tensors $\phi_{abc}$, where $a, b, c$ take values from $1$ to $N$, and partition function $Z_N=\int[d\phi]e^{-N^{3/2}S_N(\phi)}$, where
\begin{equation}
\label{eq:actionCT}
S_N(\phi) = \sum_k \lambda_k N^{-\rho(k)}I_k(\phi).
\end{equation}
Here, $I_k(\phi)$ are $O(N)^3$-invariant polynomials in the tensor components, $\lambda_k$ are coupling constants, and $\rho(k)$ are scaling exponents. Each invariant is represented by a 3-colored graph (such as the graphs in Figure \ref{fig:QuarticInv}), referred to as a bubble, whose vertices represent tensor fields and whose edges represent index contractions, with one color associated with each tensor index. The label $k$ identifies both the invariant and its associated bubble. Following \cite{Carrozza:2015adg}, we restrict this discussion to connected invariants, i.e. invariants whose associated bubbles are connected graphs in the following discussion below.

The amplitude of a connected vacuum Feynman graph $\mathcal{G}$ contributing to the free energy of a tensor model \eqref{eq:actionCT} is 
\begin{equation}
\mathcal{A}_{\mathcal{G}} \; \propto \; N^{3-\omega(\mathcal{G})},
\end{equation}
where $\omega(\mathcal{G})$ is the degree
\begin{equation} \label{eq:OMEGA}
\omega(\mathcal{G}) := 3 + \frac{3}{2}L(\mathcal{G})-\sum_{k | M_k>2} \bigg( \frac{3}{2} - \rho(k) \bigg)m_k(\mathcal{G}) - F(\mathcal{G}).
\end{equation}
The degree of the Feynman graph $\mathcal{G}$ is determined by the combinatorial properties of its 4-colored graph representation, obtained by connecting the 3-colored bubbles via propagator edges, to which a fourth color (color 0) is assigned. $M_k$ denotes the number of vertices of the bubble of type $k$ and is given by the polynomial degree of the invariant $I_k$, e.g. $M_k=4$ for quartic invariants. $L(\mathcal{G})$ denotes the number of propagator lines (edges of color 0), while $m_k(\mathcal{G})$ counts the occurrences of the bubble of type $k$ in $\mathcal{G}$. Finally, $F(\mathcal{G})$ denotes the number of faces, i.e. closed cycles alternating between color 0 and one of the other three colors. Each such face corresponds to a closed index loop and contributes a factor of $N$ to the Feynman amplitude. 

The aim of the diagrammatic approach in \cite{Carrozza:2015adg} is to choose the scaling exponents $\rho(k)$ as small as possible while ensuring the existence of a $1/N$ expansion, i.e. ensuring that the $N$-degree of $\mathcal{A}(\mathcal{G})$ is uniformly bounded from above (or equivalently, that $\omega(\mathcal{G})$ is uniformly bounded from below) for all connected vacuum diagrams $\mathcal{G}$. The motivation for choosing small scaling exponents is to retain as large a class of graphs contributing at leading order in $1/N$ as possible. The scaling prescribed in \cite{Carrozza:2015adg}, which is often referred to as the \textbf{optimal scaling}, is given by
\begin{equation}
\rho_{\text{opt}}(k) := \frac{1}{2} \sum_{l=1}^{3} \delta_l(k),
\label{eq:rhoOP}
\end{equation}
where $\delta_l(k):=C_l(k)-1$, with $C_l(k)$ denoting the number of connected components of the 2-colored subgraph obtained from the bubble of type $k$ by removing all edges of color $l$. With this choice of scaling, the degree $\omega(\mathcal{G})$ is nonnegative, and hence the $N$-degree of the amplitudes of connected vacuum diagrams is uniformly bounded from above at all loop orders.

The derivation in \cite{Carrozza:2015adg} guarantees the existence of a $1/N$ expansion for the optimal scaling but does not, in general, exclude the possibility of smaller scaling exponents admitting such an expansion. Choosing a smaller-than-optimal scaling exponent means that the lower bound on $\omega(\mathcal{G})$ derived in \cite{Carrozza:2015adg} is no longer guaranteed to be non-negative. This does not, however, imply that $\omega(\mathcal{G})$ is unbounded from below.
Furthermore, we can raise the scaling exponents above the optimal values. For $\rho(k)=\rho_{\text{opt}}(k)$, we denote the 
corresponding degree (\ref{eq:OMEGA}) by $\omega_{\text{opt}}(\mathcal{G})$. If we choose $\rho(k) = \rho_{\text{opt}}(k) +\Delta_k$ with $\Delta_k \geq 0$, the amplitude behaves as
\begin{equation}\label{eq:AgRaised}
\mathcal{A}_{\mathcal{G}} \; \propto \;
N^{3-\omega_{\text{opt}}(\mathcal{G})-\sum_{k | M_k>2} \Delta_k m_k(\mathcal{G})}.
\end{equation}
The $N$-degree of the amplitude remains uniformly bounded from above at all loop orders, since the additional contribution to the exponent is nonpositive. Therefore, raising the scaling exponents preserves the existence of a $1/N$ expansion for the amplitudes of connected vacuum diagrams.

Depending on the quantity of interest, it may be useful to derive a large-$N$ scaling from diagrams other than connected vacuum diagrams.
Although the powers of $N$ are determined by the combinatorial properties of Feynman diagrams, different classes of diagrams may dominate the large-$N$ behavior of observables and beta functions. This is illustrated in \cite{Kvedaraite:2025lgi}, where two distinct large-$N$ scalings are considered for the $O(N)$-symmetric $\phi^6$ theory. The first scaling, with scaling exponent $n=2$, is derived from the quantum effective potential, which incorporates quantum corrections to the classical potential through the finite parts of one-particle-irreducible (1PI) vacuum diagrams. At leading order in $N$, these contributions originate from tadpole diagrams. 
The second scaling, with scaling exponent $n=3/2$, is derived from the leading-$N$ contributions to the beta function. Since the tadpole diagrams do not contribute to the renormalization of the sextic coupling, different classes of diagrams contribute in determining these two scalings. 
Notice that the scaling exponent $n=3/2$ derived from the RG flow is smaller than that ($n=2$) derived from the vacuum diagrams. Importantly, both scalings yield finite beta functions in the large-$N$ limit, but the $n=2$ scaling suppresses the beta function by a factor of $1/N$. \textit{The $n=3/2$ scaling is particularly useful because it yields a finite and nonvanishing beta function as $N\to\infty$, thereby retaining nontrivial RG dynamics at leading order in $N$.}

Previous studies have shown that different large-$N$ scalings can lead to different fixed points \cite{Giombi:2018qgp,Gaetan:2026bwm}. 
A good example is the sextic $O(N)^3$-symmetric tensor model, whose 8 interaction invariants, including the prism and the wheel, are shown in Figure~\ref{fig:SexticInv}. Two large-$N$ scalings of this model have been studied in the literature: the optimal scaling and the so-called \textbf{prismatic scaling}. The latter has several scaling exponents exceeding their optimal values and was derived from the leading-$N$ contributions to the beta functions \cite{Giombi:2018qgp}, in a manner similar to that of \cite{Kvedaraite:2025lgi}.

Under the optimal scaling, the large-$N$ RG flow in $d=3-\epsilon$ dimensions, with $0<\epsilon\ll1$, is known to admit, at leading loop-order, a fixed point commonly referred to as the ``prismatic'' fixed point \cite{Fraser-Taliente:2024rql}.\footnote{Here, we reserve this terminology for the fixed point obtained under the prismatic scaling.} The inclusion of four-loop contributions to the beta functions yields two additional, so-called wheelic fixed points \cite{Gaetan:2026bwm}. In the \textbf{prismatic large-$N$ limit} (i.e. the large-$N$ limit obtained by the prismatic scaling) the same model instead has a so-called prismatic fixed point~\cite{Giombi:2018qgp}.  

The observation that different large-$N$ scalings can give rise to different fixed points is particularly interesting in the context of the search for new interacting CFTs that are analytically tractable at large $N$. 
This search has stimulated the study of various tensor field theories, including models with higher-order interactions and long-range propagators \cite{Giombi:2018qgp,Benedetti:2019eyl,Benedetti:2019rja}. Alternative large-$N$ scalings are also of interest in the context of random tensor models for quantum gravity, as they may lead to (non-melonic)  universality classes of continuum geometries \cite{Bonzom:2015axa,Lionni:2017xvn,BenGeloun:2017xbd}. Exploring alternative large-$N$ scalings provides another avenue for identifying new fixed points without modifying the underlying finite-$N$ theory.

In this paper, we investigate three aspects of quartic and sextic bosonic tensor models: the algebraic structure of their RG flows, the identification of alternative large-$N$ scalings from the beta functions and their associated fixed points, and the boundedness of their interaction potentials.

In earlier work \cite{Flodgren:2023tri,Flodgren:2024utm}, one of the authors developed a method that combines the non-associative algebra underlying the leading loop-order beta functions with linear optimization to systematically identify large-$N$ scalings. Here, we extend the algebraic description of RG flow from multiscalar $\phi^4$ theory to multiscalar $\phi^6$ theory. The algebraic formulation provides a framework for determining the complete set of scalings for which the leading loop-order beta functions remain finite at large $N$.

\textit{Motivated by the observation that different large-$N$ scalings can give rise to different fixed points, we use the algebraic formulation to systematically investigate the space of admissible scalings and their associated RG flows.} By considering \textit{all terms} in the leading loop-order beta functions, we obtain a \textbf{polyhedron of scalings} in the space of scaling exponents, containing all scalings for which these beta functions remain finite at large $N$.
To characterize scalings relative to the conventional optimal scaling, we distinguish between what we call beyond-optimal and below-optimal scalings. A scaling is \textbf{below-optimal} if at least one of its scaling exponents is lower than its optimal value, and \textbf{beyond-optimal} otherwise. Thus, by definition, the optimal scaling is included among the beyond-optimal scalings. 
While choosing scaling exponents at or above their optimal values \cite{Carrozza:2015adg} is sufficient to ensure the existence of a diagrammatic $1/N$ expansion for connected vacuum diagrams under the assumptions of the prescription, the polyhedron captures the constraints imposed by the leading loop-order RG flow. 
Although the polyhedron of scalings is unbounded, these constraints impose upper bounds in certain directions in the space of scaling exponents. By applying this method to quartic and sextic tensor models and exploring the vertices of their respective polyhedra, \textit{we identify new large-$N$ limits and non-Gaussian fixed points not captured by the optimal scaling.}

Complementary to the RG analysis, we investigate the boundedness of the interaction potentials by studying the sign properties of the individual tensor invariants. In particular, we examine whether the eight sextic invariants of the $O(N)^3$ sextic tensor model are positive definite, positive semidefinite, or sign-indefinite. Knowledge of these sign properties, established at finite $N$, provides a starting point for investigating boundedness from below of the potential.

The paper is organized as follows. In Section \ref{sec:TheoryMethod}, we review the algebraic description of RG flow for multiscalar $\phi^4$ theory \cite{Flodgren:2023tri,Flodgren:2024utm}, generalize it to multiscalar $\phi^6$ theory, and describe the construction and interpretation of the polyhedron of scalings. In Section \ref{sec:Results}, we apply the method to the quartic and sextic bosonic $O(N)^3$ tensor models. For both models, \textit{we investigate beyond-optimal and below-optimal scalings and identify new non-Gaussian fixed points} in $d=4-\epsilon$ and $d=3-\epsilon$ dimensions, respectively, all of which are saddle points of the RG flow. We also examine the sign-definiteness of the individual interaction invariants, with particular emphasis on the eight sextic invariants.


\section{Theory \& method}\label{sec:TheoryMethod}

\subsection{Algebra for multiscalar $\phi^4$ theory}

We consider multiscalar quartic theory with massless fields $\phi_A$ and Euclidean action
\begin{equation}\label{eq:L4}
S = \int d^dx \left(
\frac{1}{2}\partial_\sigma\phi_A  \, \partial_\sigma\phi_A
+ \frac{1}{4!}\lambda_{ABCD}
\; \phi_A \, \phi_B \, \phi_C \, \phi_D.
\right).
\end{equation}
$\sigma=1,\dots,d$ denotes the spacetime index. $A$ is an index that is determined by a global internal symmetry group.\footnote{It can also include indices for irreducible representations of the scalars. See examples in \cite{Flodgren:2024utm}.} For example, the $O(N)$-symmetric vector model has fields $\phi_A$ with the one index $A=1,\dots,N$. The $O(N)^3$-symmetric tensor model has fields $\phi_A=\phi_{abc}$, where $A$ is a multi-index. Each of the three indices $a,b,c$ ranges from $1$ to $N$ and transforms under a separate $O(N)$ factor. Since the scalar fields commute, only the completely symmetric part of the coupling tensor $\lambda_{ABCD}$ contributes to the interaction potential. We therefore take $\lambda_{ABCD}$ to be completely symmetric without loss of generality.

It has been shown that the leading loop-order RG flow of this multiscalar theory (\ref{eq:L4}) can be expressed via a non-associative algebra \cite{Flodgren:2023tri,Flodgren:2024utm}. Since an algebra is a vector space equipped with a product, the algebraic structure underlying the RG flow arises from two properties. First, the theory is perturbatively just-renormalizable in $d=4$ dimensions on $\mathbb{R}^4$, which implies a finite number of classically marginal\footnote{The canonical mass dimension of a classically marginal coupling is zero.} quartic interactions, for a given internal symmetry. The corresponding interaction invariants form the basis of the algebra. Second, the leading loop-order beta function is quadratic in $\lambda_{ABCD}$ \cite{Machacek:1984zw,Luo:2002ti}, 
\begin{equation} \label{eq:betaOrg}
\begin{split}
\beta_{ABCD}=\mu\frac{d}{d\mu}\lambda_{ABCD}=\frac{1}{(4\pi)^2}\bigg(\frac{1}{8}\sum_{\substack{\text{perms } \\ ABCD}}\lambda_{ABEF} \, \lambda_{EFCD} \bigg),
\end{split}
\end{equation}
from which we can define a product. 
In \eqref{eq:betaOrg} and throughout this paper, we use the Einstein summation convention for both individual indices and multi-indices. Thus, in \eqref{eq:betaOrg}, the repeated multi-indices $E$ and $F$ are summed over. $\mu$ is the renormalization scale running from the IR to the UV and $\sum_{\text{perms}}$ is a sum over all permutations of the multi-indices. 

Specifically, the basis elements $e^k_{ABCD}$ are constructed from products of Kronecker deltas and are fully symmetric under permutations of the multi-indices $A,B,C,D$. The label $k=1,\dots, K$, where $K$ is the number of independent, classically marginal quartic interaction invariants. We will often suppress the multi-indices to simplify notation, e.g. $e^k_{ABCD} \rightarrow e^k$. In this paper, we do not use Einstein summation notation for the 
label $k$. The marginal quartic coupling tensor is a linear combination of the basis elements
\begin{equation} 
\begin{split}
\lambda_{ABCD}= \sum_{k=1}^K \lambda_k
\; e^k_{ABCD},  
\end{split}
\end{equation}
where $\lambda_k$ are coupling constants. The product of the basis elements is 
\begin{equation} \label{eq:prod1}
\begin{split}
(e^l\diamond e^m)_{ABCD} \coloneq \frac{1}{8}\sum_{\text{perms}}e^l_{ABEF}
\; e^m_{EFCD}=\sum_{k=1}^K
C^{lm}_k
\; e^k_{ABCD} 
\end{split}
\end{equation}
It defines the structure constants $C^{lm}_k$. Importantly, the structure constants $C^{lm}_k$ depend on $N$ through the closed index loops in the Feynman diagrams whose amplitudes contribute to the beta functions. In the $(r+1)$-colored Feynman graph representation of order-$r$ tensor models, each closed bi-colored cycle alternating between color 0 and one of the other $r$ colors contributes a factor of $N$ \cite{Carrozza:2015adg}. The $C^{lm}_k$ are therefore polynomials in $N$ of the general form
\begin{equation} \label{eq:Cexp}
C^{lm}_k = \sum_{J=0}^{J_{\text{max}}} (C^{lm}_k)_JN^J,
\end{equation}
where the $J$-graded coefficients $(C^{lm}_k)_J$ are $N$-independent constants and $J_{\text{max}}$ is a finite nonnegative integer providing a common upper bound on the powers of $N$ for all $k,l,m$. The diagrams contributing to the leading loop-order beta functions of the quartic and sextic order-$r$ tensor models contain two and three internal propagators, respectively. Since each closed index loop requires at least two propagators in these diagrams, there can be at most one closed index loop per color. We can therefore take $J_{\text{max}}=r$, for these models. The actual number of closed index loops depends on the index contraction patterns of the corresponding interaction invariants.

\begin{figure}[htbp]
    \centering
    \includegraphics[width=0.6\textwidth]{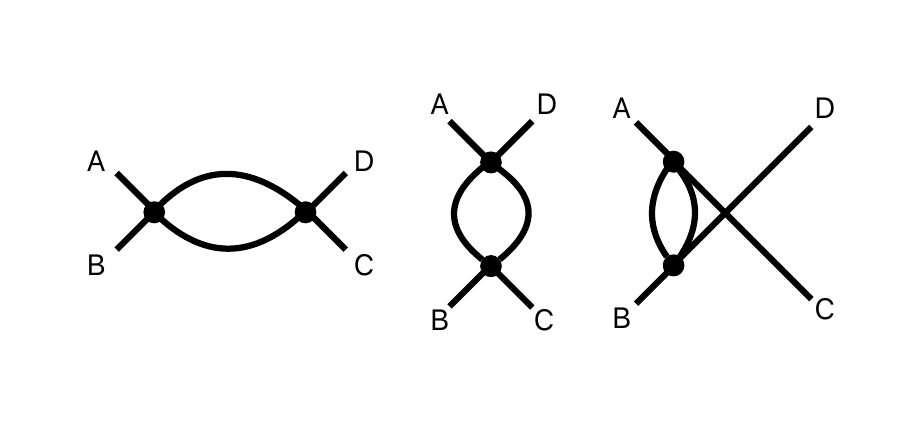}
\caption{The three diagrams contributing to the one-loop beta function of the quartic coupling tensor $\lambda_{ABCD}$. Each diagram has multiplicity of 8 corresponding to 8 different permutations of the external multi-indices.}
\label{fig:QPD}
\end{figure}

The product (\ref{eq:prod1}) is totally symmetric in the multi-indices because of the sum over permutations, which translates into the sum over the external legs of the Feynman diagrams contributing to the RG flow. There are 24 permutations that correspond to 8 copies of 3 diagrams, see Figure \ref{fig:QPD}.
This summation is also what makes the algebra non-associative in general,
\begin{equation} 
\begin{split}
(e^l\diamond e^m) \diamond e^k 
\; \neq \;
e^l\diamond (e^m \diamond e^k).
\end{split}
\end{equation}
See Appendix \ref{App:NAproof} for a discussion in terms of the associator. The algebra is commutative, in other words, $C^{lm}_k$ is symmetric in $m$ and $n$.\footnote{It is also flexible and 
metrizable.} In terms of the algebra, the one-loop beta functions are
\begin{equation} 
\label{eq:Bb1}
\beta_{ABCD}
=\sum_{k=1}^K\beta_k
\;
e^k_{ABCD}, 
\qquad 
\text{where}
\qquad
\beta_{k}
= \mu\frac{d\lambda_k}{d\mu} = \frac{1}{(4\pi)^2}\sum_{l,m=1}^K\lambda_l 
\;
\lambda_m 
\;
C^{lm}_k.
\end{equation}

It is sometimes convenient to represent the algebra as a symmetric multiplication matrix 
\begin{equation}
\left[
\begin{array}{cccc}
e^{1}\diamond e^{1}  & \dots & e^{1}\diamond e^{K}\\
\vdots  & \ddots  & \vdots  \\
e^{K}\diamond e^{1}  &\dots & e^{K}\diamond e^{K}  
\end{array}
\right].
\end{equation}
Each element of the matrix can be rewritten as a linear combination as in (\ref{eq:prod1}). Column $j$ contains all products with $e^j$, i.e. all $e^j \diamond e^k$ for every $k=1,\dots, K$.  In the system of $K$ beta functions, this corresponds to all terms containing $\lambda_j$, i.e. all terms $\lambda_j \lambda_k$ for fixed $j$ and every $k=1,\dots,K$.

\subsection{Algebra generalized to multiscalar $\phi^6$ theory}

\begin{figure}[htbp]
    \centering
    \includegraphics[width=0.3\textwidth]{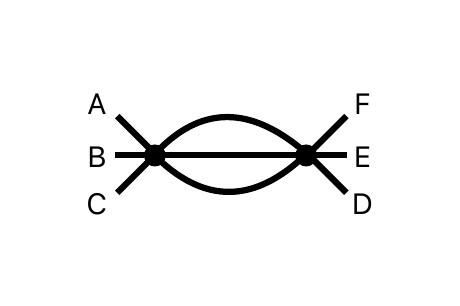}
\caption{
There are in total 10 inequivalent diagrams (including the one shown in this figure) contributing to the two-loop (leading loop-order) beta functions in the $\phi^6$ theory \eqref{eq:L6}. Each of the 10 diagrams has a multiplicity of 72 corresponding to 72 different permutations of the external multi-indices.}
\label{fig:FigSext2Loop}
\end{figure}

Next, we consider massless multiscalar $\phi^6$ theory with Euclidean action
\begin{equation}\label{eq:L6}
S = \int d^dx \left(
\frac{1}{2}\partial_\sigma   \phi_A \, \partial_\sigma\phi_A
+ \frac{1}{6!}\lambda_{ABCDEF} \,
\phi_A  \phi_B  \phi_C  \phi_D  \phi_E  \phi_F.
\right).
\end{equation}
$\lambda_{ABCDEF}$ is chosen to be completely symmetric in the multi-indices. This theory shares the same two properties that enabled us to define an algebra for the quartic model. Namely that, it is just-renormalizable\footnote{The most general renormalizable massless $\phi^6$ theory includes $\phi^4$ interactions. We choose a theory where the $\phi^4$ interactions are fine-tuned to zero. Symmetry under $\phi \rightarrow -\phi$ forbids odd-degree interactions.} in $d=3$ dimensions on $\mathbb{R}^3$, and its leading loop-order beta function is quadratic in 
$\lambda_{ABCDEF}$ 
\begin{equation}
\begin{split} 
\beta_{ABCDEF} 
&= \mu\frac{d}{d\mu}\lambda_{ABCDEF} 
= \frac{1}{(8\pi)^2}\bigg(\frac{1}{108}\sum_{\substack{\text{perms}}} \lambda_{ABCGHJ}\lambda_{GHJDEF}\bigg).
\end{split} 
\label{eq:SexticBeta0}
\end{equation}
$\sum_{\text{perms}}$ is a sum over all permutations of the multi-indices. In this model the leading loop-order beta functions are given by two-loop diagrams (see Figure \ref{fig:FigSext2Loop}).
The general expressions for the two-loop beta functions are derived in \cite{Jack:2015tka,Osborn:2017ucf}.\footnote{The factor $1/108$ can be derived from the general expressions for the two-loop beta function in \cite{Osborn:2017ucf}.}

We can once again define an algebra with symmetric basis elements $e^k_{ABCDEF}$ that make up the marginal sextic coupling tensor
\begin{equation} 
\begin{split}
\lambda_{ABCDEF}=\sum_{k=1}^K \lambda_k
\; e^k_{ABCDEF}, 
\end{split}
\end{equation}
where $\lambda_k$ are coupling constants, and a product 
\begin{equation} \label{eq:prod2}
\begin{split}
(e^l\diamond e^m)_{ABCDEF} \coloneq \frac{1}{108}\sum_{\substack{\text{perms } \\ ABCDEF}} e^l_{ABCGHJ} \; e^m_{GHJDEF}=\sum_{k=1}^K C^{lm}_k
\; e^k_{ABCDEF}. 
\end{split}
\end{equation}
The label $k$ goes from 1 to the number of marginal sextic interaction invariants $K$. The algebra is symmetric and non-associative, due to the sum over permutations. In terms of the algebra, the leading loop-order beta functions are
\begin{equation} \label{eq:Bb2}
\beta_{ABCDEF}
= \sum_{k=1}^K\beta_k
\;
e^k_{ABCDEF}, 
\qquad
\text{where}
\qquad
\beta_{k}
= \frac{1}{(8\pi)^2}\sum_{l,m=1}^KC^{lm}_k\lambda_l \lambda_m.
\end{equation}
Exactly as for the quartic model (\ref{eq:L4}), $C^{lm}_k$ contains factors of $N$ due to the closed index loops in the diagrams that contribute to the beta functions (\ref{eq:Cexp}). 

Note that we use the same symbol $\diamond$ for the products of the quartic \eqref{eq:prod1} and sextic \eqref{eq:prod2} algebras, as they play the same role in our analysis of large-$N$ scalings.

\subsection{Large $N$ scalings}
\label{sec:MethN}

The algebraic method for identifying large-$N$ scalings applies to both the quartic~\eqref{eq:L4} and the sextic~\eqref{eq:L6} multiscalar models. It also extends to symmetry groups with several group-size parameters, such as the bifundamental model with $O(N)\times O(M)$ symmetry~\cite{Flodgren:2024utm}. We give a brief summary of this algebraic method, focused on models with only one group-size parameter $N$. It applies to the quartic and sextic algebras in the same way, which is why we will drop the indices in the subscript from the notation and use $e^k$ instead of $e^k_{ABCD}$ and $e^k_{ABCDEF}$. 

We consider a model with a specific global symmetry group, such as $O(N)^3$, and its finite-$N$ beta functions $\beta_{\lambda_k}$. The model specifies the basis elements $e^k$. The label $k=1,\dots,K$ where $K$ is the number of marginal interaction invariants, each of which has an associated  coupling constant $\lambda_k$. To study the model at large $N$, we make an ansatz for the rescaling of the basis elements and coupling constants
\begin{equation} 
\label{eq:scalingdef}
E^k 
\coloneq 
N^{-n(k)}
e^k
\,,
\qquad
\Lambda_k 
\coloneq N^{n(k)}\lambda^k,
\end{equation}
where $n(k)$ real numbers called \textbf{scaling exponents}. We assume
\begin{equation} \label{eq:n}
n(k) \geq 0, \qquad \forall{k}.
\end{equation} 
We denote the \textbf{optimal scaling exponents}, as determined by the method of \cite{Carrozza:2015adg}, by $n_{\text{opt}}(k)$.

The rescaled algebra has products of the form
\begin{equation} \label{eq:EECE}
\begin{split}
E^l \diamond E^m = \sum_{k=1}^K N^{n(k)-n(l)-n(m)}
\; C^{lm}_kE^k. 
\end{split}
\end{equation}
We rescale the beta functions \eqref{eq:Bb1} and \eqref{eq:Bb2} and obtain
\begin{equation} \label{eq:bbce}
\begin{split}
\beta_{\Lambda_k} = \kappa \sum_{l,m=1}^K N^{n(k)-n(l)-n(m)}C^{lm}_k\Lambda_l\Lambda_m.
\end{split}
\end{equation}
where $\kappa=1/(4\pi)^2$ for $\phi^4$ theory and $\kappa=1/(8\pi)^2$ for $\phi^6$ theory. 
The key factors are the exponents of $N$, which can be obtained in either the algebra or beta function formulations. We choose to stick to the algebra perspective in this section. Our goal is to find all scalings, i.e. sets of $\{n(1),\dots,n(K)\}$, such that the algebra of the rescaled elements $E^k$ \eqref{eq:EECE} (equivalently the set of leading loop-order beta functions \eqref{eq:bbce}) contains no terms that diverge as $N \rightarrow \infty$. 

Recall that the structure constants $C^{lm}_k$ contain factors of $N$ raised to non-negative integer powers (\ref{eq:Cexp}). The right-hand side of (\ref{eq:EECE}) can, using \eqref{eq:Cexp}, be expressed as the linear combination
\begin{equation} 
\begin{split}
\sum_{k=1}^K\sum_{J=0}^{J_{\text{max}}} N^{n(k)-n(l)-n(m)+J} (C^{lm}_k)_J E^k
\,.
\end{split}
\end{equation}
To ensure that the algebra product remains finite in the large-$N$ limit, we impose the inequalities
\begin{equation} \label{eq:nineq}
\begin{split}
n(k)-n(l)-n(m) + J \leq 0,
\end{split}
\end{equation}
for all $k,l,m\in\{1,\dots,K\}$ and $J\in\{0,\dots,J_{\text{max}}\}$ for which $(C^{lm}_k)_J\neq 0$.

The corresponding term in $E^l \diamond E^m$ survives the large-$N$ limit if the inequality \eqref{eq:nineq} is saturated and vanishes if it is strict. By imposing these inequalities on all nonzero terms in the multiplication table of the rescaled algebra,
\begin{equation}
\left[
\begin{array}{cccc}
E^{1}\diamond E^{1}  & \dots & E^{1}\diamond E^{K}\\
\vdots  & \ddots  & \vdots  \\
E^{K}\diamond E^{1}  &\dots & E^{K}\diamond E^{K}  
\end{array}
\right],
\end{equation}
we obtain a system of linear inequalities for the scaling exponents $n(k)$, which we call the \textbf{exponent conditions}.\footnote{These inequalities are imposed in addition to the nonnegativity assumption \eqref{eq:n}. Note that this nonnegativity condition may also arise directly as an exponent condition.} These conditions ensure that all structure constants of the rescaled algebra remain finite in the large-$N$ limit.
The exponent conditions constitute a system of at most $\frac{1}{2}(J_{\text{max}}+1)K^2(K+1)$ linear inequalities in the scaling exponents. These inequalities define a convex polyhedron in the space of scaling exponents $\{n(k)\}$, which we call the \textbf{polyhedron of scalings}. Our analysis is thus restricted to scalings belonging to
this polyhedron (its boundary and interior).

The beta functions can give rise to both \textbf{essential} and \textbf{redundant} exponent conditions. Essential conditions constitute a set of inequalities such that removing any one of them alters the polyhedron of scalings. Redundant conditions are implied by the essential conditions and can therefore be omitted without altering the polyhedron. Furthermore, several terms in the beta functions may give rise to the same exponent condition (inequality). We refer to such conditions as \textbf{degenerate}. \textit{Thus, although each inequality corresponds to at least one term in the beta functions, not all inequalities are required to define the polyhedron of scalings.} Importantly, in the interior of the polyhedron, all exponent conditions are satisfied strictly. The corresponding terms in the beta functions, from which the inequalities originated, are therefore suppressed by negative powers of $N$ and vanish in the large-$N$ limit. At the boundary, at least one exponent condition is saturated and thus at least one term in the set of beta functions will survive the large-$N$ limit.
\textit{All scalings belonging to the polyhedron (interior and boundary), lead to algebras without divergences in the large-$N$ limit.} Equivalently, for all scalings in the polyhedron, the beta functions $\beta_{\Lambda_k}$ of the rescaled couplings remain finite in the large-$N$ limit at the considered perturbative order. 
We will discuss the properties of the polyhedron in Section \ref{sec:PolyInt}.

To characterize the scalings belonging to the polyhedron, we classify them relative to the optimal scaling~\eqref{eq:rhoOP} of~\cite{Carrozza:2015adg}. We distinguish between two categories of scalings:
\begin{equation}
\boxed{
\begin{aligned}
\text{Below-optimal:}\quad
&\exists\, k \;\; {\text{such that}} \;\; \ n(k)<n_{\mathrm{opt}}(k),
\\
\text{Beyond-optimal:}\quad
&n(k)\geq n_{\mathrm{opt}}(k),\quad \forall k.
\end{aligned}
}
\end{equation}
In particular, the optimal scaling itself belongs to the beyond-optimal category. All beyond-optimal scalings will preserve the existence of a $1/N$ expansion for the amplitudes of connected vacuum diagrams, as shown in \eqref{eq:AgRaised}. This is not guaranteed for the below-optimal scalings. All scalings other than the optimal one are called \textbf{non-optimal}.

A natural question is whether the optimal scaling can be recovered from the exponent conditions alone. The polyhedron of scalings can be viewed as the feasible region of a linear programming (LP) problem. A so-called \textbf{LP-optimal scaling} can be obtained by solving the LP-problem by minimizing a suitable linear objective function of the scaling exponents, e.g. using the simplex algorithm. However, the resulting scaling need not coincide with the optimal scaling of \cite{Carrozza:2015adg} defined in Section \ref{sec:intro}.
For the quartic homogeneous\footnote{The inhomogeneous model has $O(N_1)\times O(N_2)\times O(N_3)$ symmetry.} trifundamental model, i.e. $O(N)^3$-symmetric $\phi^4$ theory of order-3 tensors, the optimal scaling and the LP-optimal scaling have been shown to coincide \cite{Flodgren:2024utm}. As we shall see, however, the
polyhedron of scalings for the $O(N)^3$-symmetric $\phi^6$ theory also contains below-optimal scalings. This motivates the inclusion of below-optimal scalings in our analysis.

\subsection{Example: 3-dim. polyhedron for sextic $O(N)^2$ matrix model}

\begin{figure}[htbp]
    \centering
    \includegraphics[width=0.35\textwidth]{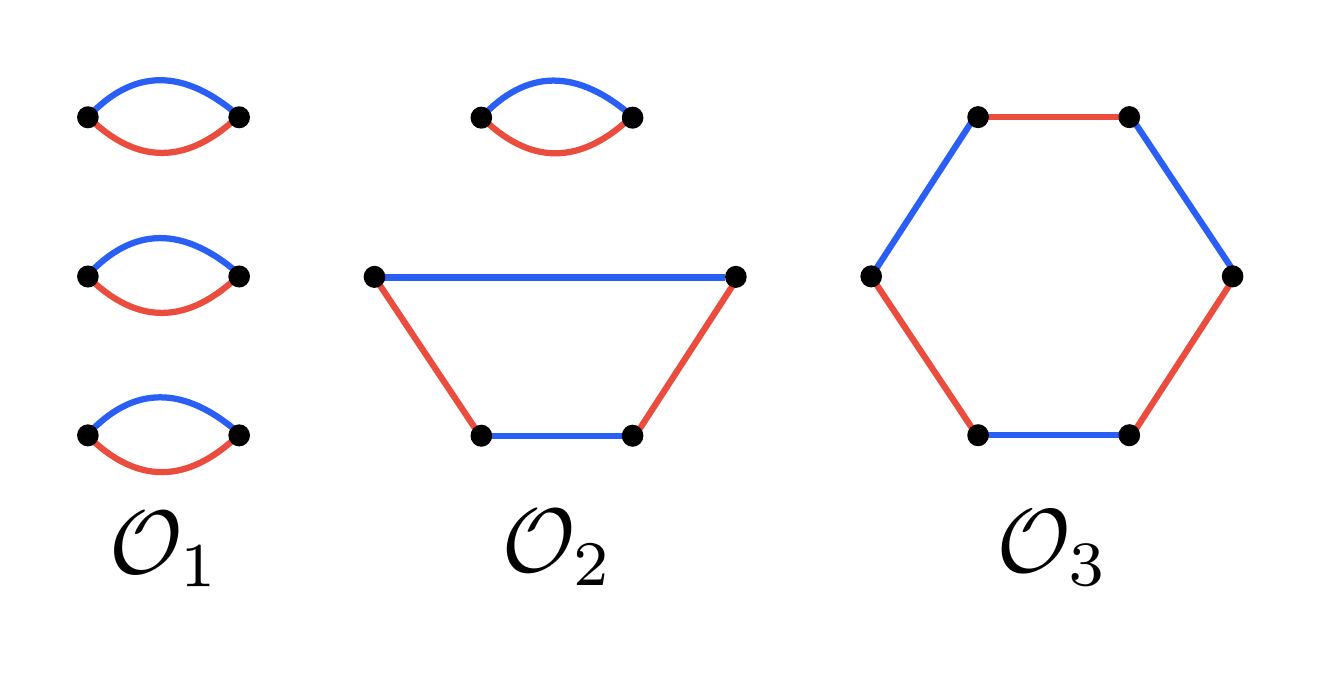}
\caption{The 
interaction invariants of the sextic $O(N)^2$ model. Each vertex represents a field $\phi_{ab}$, and each colored edge represents an index contraction, with a distinct color assigned to each of the two indices.} 
\label{fig:ON2Inv}
\end{figure}

To illustrate the polyhedron of scalings, we present a concrete example, by considering the $O(N)^2$-symmetric sextic matrix model.\footnote{We use $O(N)^2$ as a shorthand for the symmetry
of the model, whose full symmetry group is $(O(N)^2/\mathbb{Z}_2)\rtimes S_2$.} The model has fields $\phi_{ab}$, with $a,b=1,\dots,N$, and admits only three independent sextic interaction invariants, 
\begin{equation}
\begin{aligned}
& \mathcal{O}_1=\left(
\phi_{a b} \phi_{a b}\right)^3 
\\ 
& \mathcal{O}_2=\phi_{a b} \phi_{a b}  \phi_{a_1 b_1}  \phi_{a_2 b_1} \phi_{a_2 b_2} \phi_{a_1 b_2} \\ 
& \mathcal{O}_3=\phi_{a_1 b_1} \phi_{a_2 b_1}  \phi_{a_2 b_2}  \phi_{a_3 b_2}  \phi_{a_3 b_3} \phi_{a_1 b_3}, 
\end{aligned}
\end{equation}
shown in Figure \ref{fig:ON2Inv}. The symmetric basis elements $e^1_{ABCDEF}$, $e^2_{ABCDEF}$, and $e^3_{ABCDEF}$ of the algebra contain 15, 90, and 120 distinct products of Kronecker deltas, respectively. Therefore, we choose not to show them explicitly.\footnote{In Section \ref{sec:kvart}, we give explicit expressions for the basis elements $e^k_{ABCD}$ for the quartic model, see (\ref{eq:ONNM_basis}).} They are normalized such that 
\begin{equation}
\begin{split} 
e^k_{ABCDEF} \, \phi_A \phi_B \phi_C \phi_D \phi_E \phi_F 
= \mathcal{O}_k. 
\end{split}
\end{equation}

\begin{figure}[htbp]
  \centering
  \includegraphics[width=0.4\textwidth]{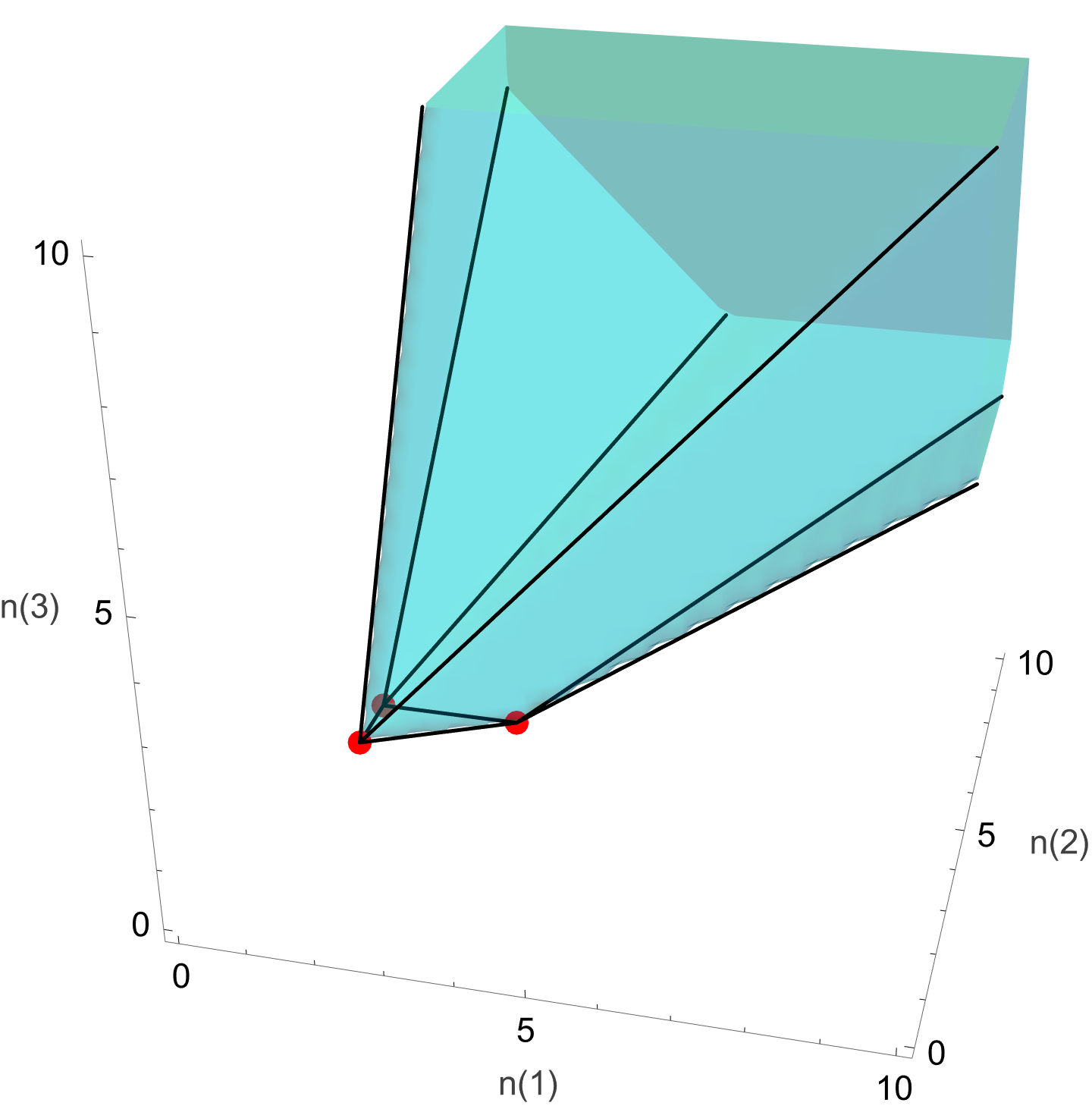}
\caption{The 3-dimensional unbounded polyhedron for the $O(N)^2$ symmetric $\phi^6$ matrix model.} 
\label{fig:3d}
\end{figure}

\begin{figure}[ht]
\centering
\begin{subfigure}[b]{0.32\textwidth}
\centering
\includegraphics[width=0.9\textwidth]{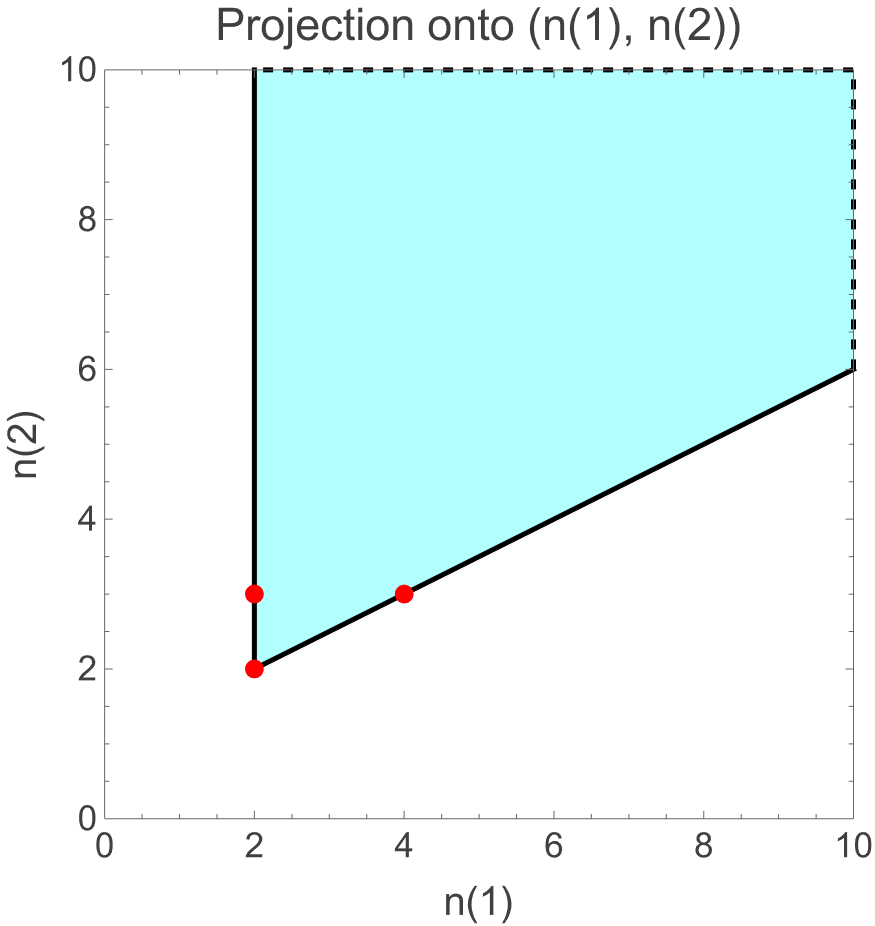}
\caption{$(n(1),n(2))$}
\label{fig:polyP12}
\end{subfigure}
\hfill
\begin{subfigure}[b]{0.32\textwidth}
\centering
\includegraphics[width=0.9\textwidth]{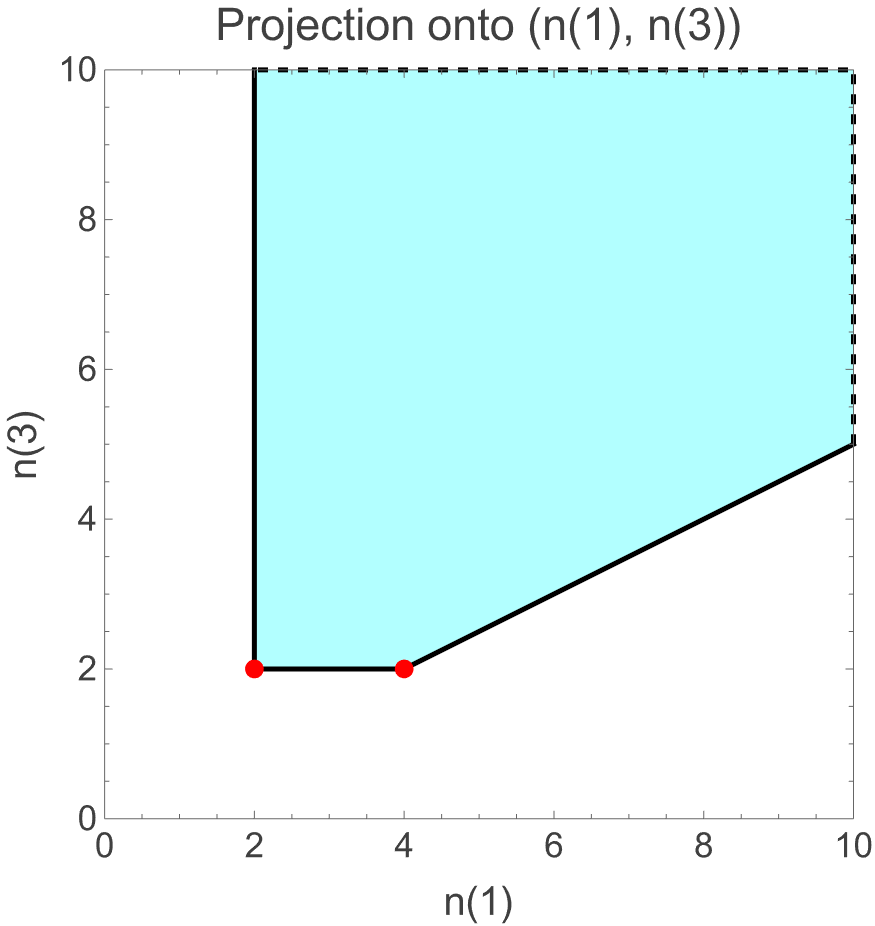}
\caption{$(n(1),n(3))$}
\label{fig:polyP13}
\end{subfigure}
\hfill
\begin{subfigure}[b]{0.32\textwidth}
\centering
\includegraphics[width=0.9\textwidth]{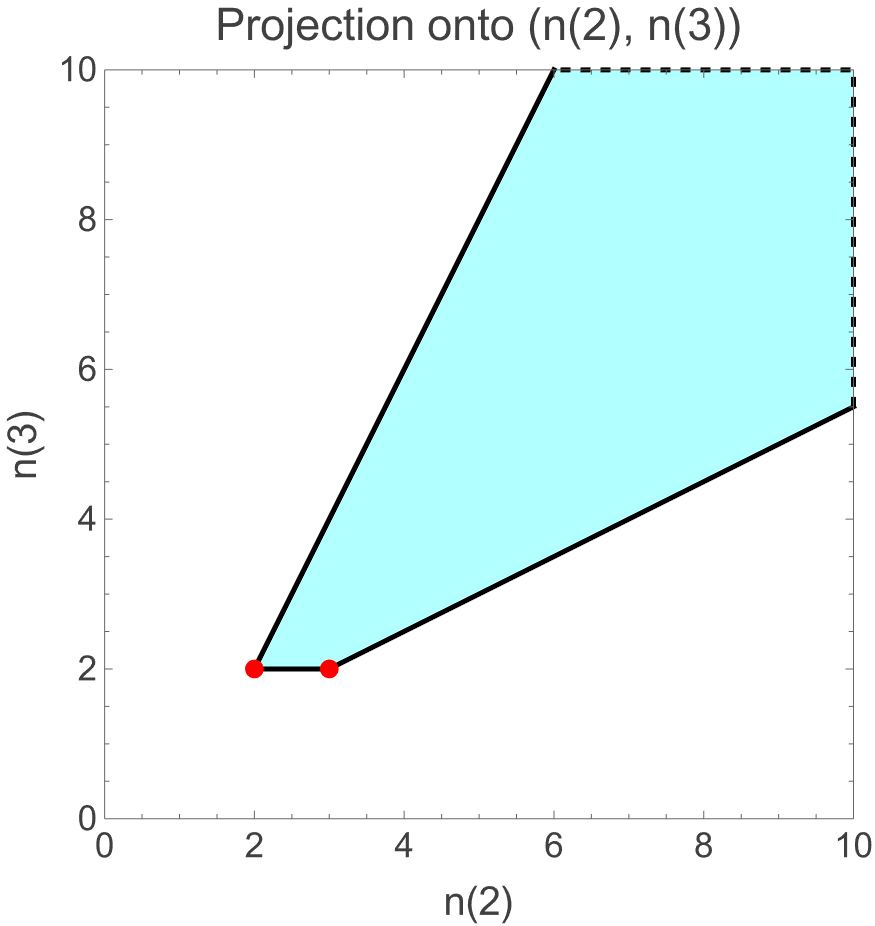}
\caption{$(n(2),n(3))$}
\label{fig:polyP23}
\end{subfigure}
\caption{The projections of the 3-dimensional polyhedron onto 2-dimensional planes. The red dots are the three vertices \eqref{eq:n3}. The dashed lines signify unbounded directions.}
\label{fig:polyTOT}
\end{figure}

The finite-$N$ beta functions are calculated via index contractions of the multi-indices $A=ab$ according to (\ref{eq:SexticBeta0}), and are
\begin{equation}
\begin{aligned}
\beta_1 ={}& \frac{1}{(8\pi)^2} \frac{1}{90}\bigg( 24(22+3N^2)\lambda_1^2 +4\big(21+N(2+N)\big)\lambda_2^2 
\\ 
&
+12(3+2N)\lambda_2\lambda_3 +21\lambda_3^2 +48\lambda_1\big((2+4N)\lambda_2+3\lambda_3\big) \bigg),
\\[6pt]
\beta_2 ={}& \frac{1}{(8\pi)^2} \frac{1}{45}\bigg( 8(8+7N)\lambda_2^2 +6\big(38+N(4+N)\big)\lambda_2\lambda_3 \\ &+9(8+3N)\lambda_3^2 +24\lambda_1\big((18+N^2)\lambda_2 +6(1+N)\lambda_3\big) \bigg),
\\[6pt]
\beta_3 ={}& \frac{1}{(8\pi)^2}\frac{1}{90}\bigg( 8(32+N^2)\lambda_2^2 +48(9+4N)\lambda_2\lambda_3 \\ &+3\lambda_3\big(160\lambda_1 +\big(100+3N(8+N)\big)\lambda_3\big) \bigg).
\end{aligned}
\end{equation}
Introducing a general rescaling of the couplings,
\begin{equation}
\begin{aligned}
\Lambda_1 \coloneq N^{n(1)}\lambda_1
\,,
\qquad
\Lambda_2 \coloneq N^{n(2)}\lambda_2
\,,
\qquad
\Lambda_3 \coloneq N^{n(3)}\lambda_3, 
\end{aligned}
\end{equation}
where we assume $n(k) \geq 0$ for $k=1,2,3$, as in (\ref{eq:n}). By imposing the conditions (\ref{eq:nineq}) to ensure that the leading loop-order beta functions remain finite in the large-$N$ limit, we obtain the following exponent conditions:
\begin{equation}
\begin{aligned}
\label{eq:ineqsexticON2}
n(1) &\geq 2,\\
n(1)-n(2)+n(3) &\geq 1,\\
2n(2)-n(1) &\geq 2,\\
2n(2)-n(3) &\geq 2,\\
n(3) &\geq 2,\\
2n(3)-n(1) &\geq 0,\\
2n(3)-n(2) &\geq 1.
\end{aligned}
\end{equation}
In the three-dimensional space of scaling exponents $(n(1),n(2),n(3))$, these inequalities \eqref{eq:ineqsexticON2} define an unbounded polyhedron with three vertices,
\begin{equation}
\label{eq:n3}
\begin{aligned}
(4,3,2), \qquad (2,3,2), \qquad (2,2,2).
\end{aligned}
\end{equation}
The 3-dimensional polyhedron is shown in Figure \ref{fig:3d}. 
The projections of the polyhedron onto the three coordinate planes are shown in Figure \ref{fig:polyTOT}.

The polyhedron contains all scalings for which the leading loop-order perturbative beta functions $\beta_{\Lambda_k}$ of the rescaled couplings  remain finite in the large-$N$ limit. At each vertex, at least three of the exponent conditions (\ref{eq:ineqsexticON2}) are simultaneously saturated, while at each edge at least two are saturated and at each facet (two-dimensional face) at least one. 

Recall that each saturated condition corresponds to at least one term in the beta functions surviving the large-$N$ limit, i.e. at least one $O(1)$ term in the $1/N$-expansion, and that a single condition may correspond to several terms in the beta functions. \textit{The vertices of the polyhedron are therefore of particular interest, as they correspond to maximal sets of simultaneously saturated exponent conditions and hence to maximal sets of terms in the beta functions surviving the large-$N$ limit.}

Figure \ref{fig:polyTOT} illustrates that the scaling exponents cannot be increased arbitrarily and independently of one another without risking leaving the polyhedron and thereby introducing divergences in the large-$N$ beta functions. For example, Figure \ref{fig:polyP12} shows that $n(2)$ can be increased arbitrarily for any fixed admissible value of $n(1)$, whereas the reverse does not hold. For a fixed value of $n(2)=4$, $n(1)$ cannot be increased beyond 6 without leaving the projected polyhedron. However, both scaling exponents can be increased simultaneously along suitable unbounded directions. This illustrates the coupled nature of the exponent conditions.

Of the three vertices (\ref{eq:n3}), $(n(1),n(2),n(3))=(4,3,2)$ corresponds to the optimal scaling obtained from the 't Hooft scaling prescription \cite{HOOFT1974461,Jepsen:2023pzm}, while the other two correspond to below-optimal scalings. It turns out the below-optimal scalings of this model have several non-Gaussian fixed points. 
They are discussed in Appendix \ref{App:O2}.

\subsection{Polyhedron of scalings}\label{sec:PolyInt}

Let us now present the polyhedron of scalings in general terms. The polyhedron of scalings contains all scalings for which the leading loop-order beta functions remain finite at large $N$ for a model with $K$ interaction invariants. As a polyhedron, in general it is convex\footnote{Any polyhedron created by linear inequalities is convex because each linear inequality defines a closed half-space.}, full-dimensional, unbounded, and lives in the nonnegative\footnote{We assume nonnegative scaling exponents \eqref{eq:n}.} orthant $\mathbb{R}^K_{\geq 0}$. To demonstrate its unboundedness, we consider any $\bar{n}=\big(n(1),\dots,n(K)\big)$ that satisfies all exponent conditions and introduce a uniform global shift of the scaling exponents, 
\begin{equation}
\begin{aligned}
\bar{n}' = \bar{n} + t(1,\dots,1),
\end{aligned}
\end{equation}
where $t \geq 0$. 
The shifted scaling $\bar{n}'$ satisfies all inequalities in (\ref{eq:nineq}), since
\begin{equation}
\begin{aligned}
n'(k) - n'(l) - n'(m) + J = n(k) - n(l) - n(m) -t + J \leq 0. 
\end{aligned}
\end{equation}
Hence, the polyhedron is unbounded in the direction $(1,\dots,1)$. This argument also establishes full-dimensionality, i.e. that the polyhedron has the same dimension as its ambient space. For any $t>0$, all exponent conditions (\ref{eq:nineq}) are satisfied strictly by the shifted scaling exponents $n'(k)$, which are themselves strictly positive. Consequently, $\bar{n}'$ lies in the interior of the polyhedron, demonstrating that the polyhedron has a nonempty interior in $\mathbb{R}^K$ and is therefore $K$-dimensional. The unboundedness does not imply that the scaling exponents can be raised arbitrarily and independently of each other. It does, however, guarantee the existence of beyond-optimal scalings. As we will see later, the existence of below-optimal scalings is model-dependent. 

Recall that the linear inequalities that make up the polyhedron are derived from the terms in the leading loop-order beta functions. However, due to redundant inequalities and degeneracies among the exponent conditions, the correspondence is not one-to-one between terms of the leading loop-order beta function and the inequalities. Each saturated exponent condition corresponds to at least one term surviving the large-$N$ limit, i.e. one $O(1)$ term is non-zero in the $1/N$ expansion, whereas a strict inequality implies that the corresponding terms vanish, i.e. all corresponding terms have negative powers of $N$ and vanish as $N \rightarrow \infty$. In the interior of the polyhedron, all exponent conditions are satisfied strictly. \textit{Therefore, any scaling corresponding to an interior point yields vanishing leading loop-order beta functions in the large-$N$ limit.} On the boundary of the polyhedron, the number and combination of terms that survive depend on which face the scaling belongs to. 

A face of a polyhedron is obtained by saturating one or more of its defining linear inequalities. Geometrically, it is the intersection of the polyhedron with a supporting hyperplane. An $x$-dimensional face is called an $x$-face. Therefore, vertices are 0-faces, edges are 1-faces, and (for a $K$-dimensional polyhedron) $(K-1)$-faces are called facets.
Points in the {\textbf{relative interior}}\footnote{The interior of a face considered within its own dimension rather than the ambient space $\mathbb{R}^K$. For example, the relative interior of an edge consists of all points on the edge excluding its endpoints.} of a given face have the same set of saturated conditions and therefore yield identical leading loop-order beta functions in the large-$N$ limit. However, the powers of $N$ suppressing the subleading terms may vary across the relative interior of the face.

An important point to be paid attention to concerns the nonnegativity constraints on the scaling exponents (\ref{eq:n}). Whether these constraints follow from the exponent conditions is model-dependent. If they arise directly as exponent conditions, their saturation corresponds to terms in the leading loop-order beta functions surviving the large-$N$ limit. If, instead, they are imposed separately, their saturation does not necessarily imply the survival of any such terms. Therefore, we have to be cautious when counting the number of surviving terms. In the following discussion, we assume that all inequalities defining the polyhedron originate from terms in the leading loop-order beta functions.

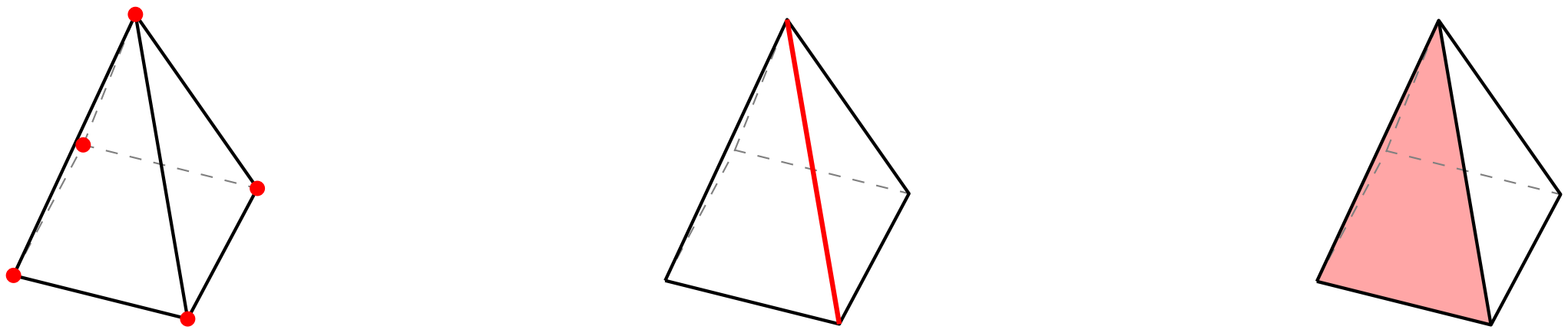
\begin{figure}[ht]
\centering
%
\begin{subfigure}[b]{0.32\textwidth}
\centering
\begin{tikzpicture}[scale=0.75, line join=round]
\coordinate (A) at (-1.4,-0.5);
\coordinate (B) at (0.6,-1.0);
\coordinate (C) at (1.4,0.5);
\coordinate (D) at (-0.6,1.0);
\coordinate (T) at (0,2.5);
\draw[dashed,gray] (A)--(D)--(C);
\draw[dashed,gray] (D)--(T);
\draw[thick] (A)--(B)--(C)--(T)--(A);
\draw[thick] (B)--(T);
\foreach \p in {A,B,C,D,T}
    \fill[red] (\p) circle (2.5pt);
\end{tikzpicture}
\caption{Vertices}
\label{fig:PolyEx-vertices}
\end{subfigure}
\hfill
\begin{subfigure}[b]{0.32\textwidth}
\centering
\begin{tikzpicture}[scale=0.75, line join=round]
\coordinate (A) at (-1.4,-0.5);
\coordinate (B) at (0.6,-1.0);
\coordinate (C) at (1.4,0.5);
\coordinate (D) at (-0.6,1.0);
\coordinate (T) at (0,2.5);
\draw[dashed,gray] (A)--(D)--(C);
\draw[dashed,gray] (D)--(T);
\draw[thick] (A)--(B)--(C)--(T)--(A);
\draw[thick] (B)--(T);
\draw[red,very thick] (B)--(T);
\end{tikzpicture}
\caption{Edge}
\label{fig:PolyEx-edge}
\end{subfigure}
\hfill
\begin{subfigure}[b]{0.32\textwidth}
\centering
\begin{tikzpicture}[scale=0.75, line join=round]
\coordinate (A) at (-1.4,-0.5);
\coordinate (B) at (0.6,-1.0);
\coordinate (C) at (1.4,0.5);
\coordinate (D) at (-0.6,1.0);
\coordinate (T) at (0,2.5);
\fill[red!35] (T)--(A)--(B)--cycle;
\draw[dashed,gray] (A)--(D)--(C);
\draw[dashed,gray] (D)--(T);
\draw[thick] (A)--(B)--(C)--(T)--(A);
\draw[thick] (B)--(T);
\end{tikzpicture}
\caption{Facet}
\label{fig:PolyEx-facet}
\end{subfigure}
\caption{The square pyramid is a ($K=3$)- dimensional polyhedron formed by the intersection of five closed half-spaces, each defined by a linear inequality. Of the five vertices in (\ref{fig:PolyEx-vertices}), four simultaneously saturate three inequalities, while the apex saturates four. In the relative interior of each edge, exactly two inequalities are saturated, whereas in the relative interior of each facet, exactly one inequality is saturated.
}
\label{fig:PolyEx}
\end{figure}

At a vertex, at least $K$ exponent conditions are simultaneously saturated. Thus, at least $K$ terms in the set of beta functions survive the large-$N$ limit. Similarly, at an edge at least $(K-1)$ exponent conditions are saturated, while at a 2-face at least $(K-2)$ conditions are saturated. This is illustrated for a three-dimensional polyhedron in Figure \ref{fig:PolyEx}.
More generally, at a point in the relative interior of an $x$-face, at least $(K-x)$ exponent conditions are saturated. Hence, at least $(K-x)$ terms in the leading loop-order beta functions survive the large-$N$ limit. The number of surviving terms can exceed this lower bound, both because more than $(K-x)$ exponent conditions may be saturated and because several terms may give rise to the same exponent condition. In particular, a facet corresponds to the saturation of at least one exponent condition and therefore to the survival of at least one term.
Moving from the relative interior of a face to that of a higher-dimensional face containing it, e.g. from an edge to an adjacent 2-face reduces the number of terms surviving the large-$N$ limit. Therefore, the codimension of a face provides a lower bound on the number of terms in the leading loop-order beta functions that survive the large-$N$ limit. Table \ref{tab:PolyTerms} summarizes the minimum number of surviving terms associated with the faces of a $K$-dimensional polyhedron.\footnote{For a $x$-dimensional face, this lower bound holds provided that at least $(K-x)$ distinct exponent conditions are saturated.} As explained earlier, in the interior of the polyhedron no terms in the leading loop-order beta functions survive the large-$N$ limit.
\begin{table}[h]
  \centering
\begin{tabular}{|l|c|c|}
    \hline
    \textbf{Face} & \textbf{Face dimension} & \textbf{Codimension} \\ \hline
    Vertex & $0$ & $K$ \\ \hline
    Edge & $1$ & $K-1$ \\ \hline
    General face & $x$ & $K-x$ \\ \hline
    Facet & $K-1$ & $1$ \\ \hline
    Polyhedron itself 
    & $K$ & $0$ \\ \hline
\end{tabular}
  \caption{Dimensions and codimensions of the faces of a
$K$-dimensional polyhedron. The codimension of each face
provides a lower bound on the number of terms in the
leading loop-order beta functions that survive the large-$N$ limit for
scalings chosen from its relative interior, where
$x\in\{0,\dots,K\}$. For scalings in the interior of the polyhedron this bound is exact and 0 terms survive.}
  \label{tab:PolyTerms}
\end{table}

As the number of independent interaction invariants increases, so does the dimensionality of the polyhedron, generally resulting in a more complicated face structure. For models with many invariants, we restrict our analysis to scalings associated with the vertices of the polyhedron, which we call {\bf{vertex scalings}}, {\it{since we are mainly interested in retaining as many terms as possible in the large-$N$ beta functions.}} The motivation is to preserve as much of the RG structure of the original finite-$N$ model as possible in the large-$N$ approximation. As we shall see, already for the $O(N)^3$ sextic model with its 8 independent interaction invariants, the polyhedron has on the order of $10^3$ vertices.

Including higher loop-order contributions to the beta functions would generally introduce additional exponent conditions involving more scaling exponents. While a quadratic term in the beta functions relates at most three scaling exponents, a cubic term relates at most four, and so on. The additional inequalities may either further restrict the polyhedron or leave it unchanged if they are redundant.


\section{Results: tensor models} \label{sec:Results}

Using the algebraic method presented in Section \ref{sec:TheoryMethod}, we determine the full set of large-$N$ scalings for two bosonic order-3 tensor field theories with $O(N)^3$ symmetry, the quartic ($\phi^4$) and sextic ($\phi^6$) models, based on their leading loop-order RG flow equations. We then search for purely real non-Gaussian fixed points in $d=4-\epsilon$ and $d=3-\epsilon$ dimensions, respectively, across all admissible scalings, including the below-optimal ones. For both models, we identify a wide range of large-$N$ scalings and several previously unknown real non-Gaussian fixed points, albeit none of which are stable under the RG flow. In addition, for the sextic $O(N)^3$ model, we investigate whether each of the 8 interaction invariants is bounded from below. 

\subsection{$\phi^4$ theory}\label{sec:kvart}

\begin{figure}[htbp]
    \centering
    \includegraphics[width=0.5\textwidth]{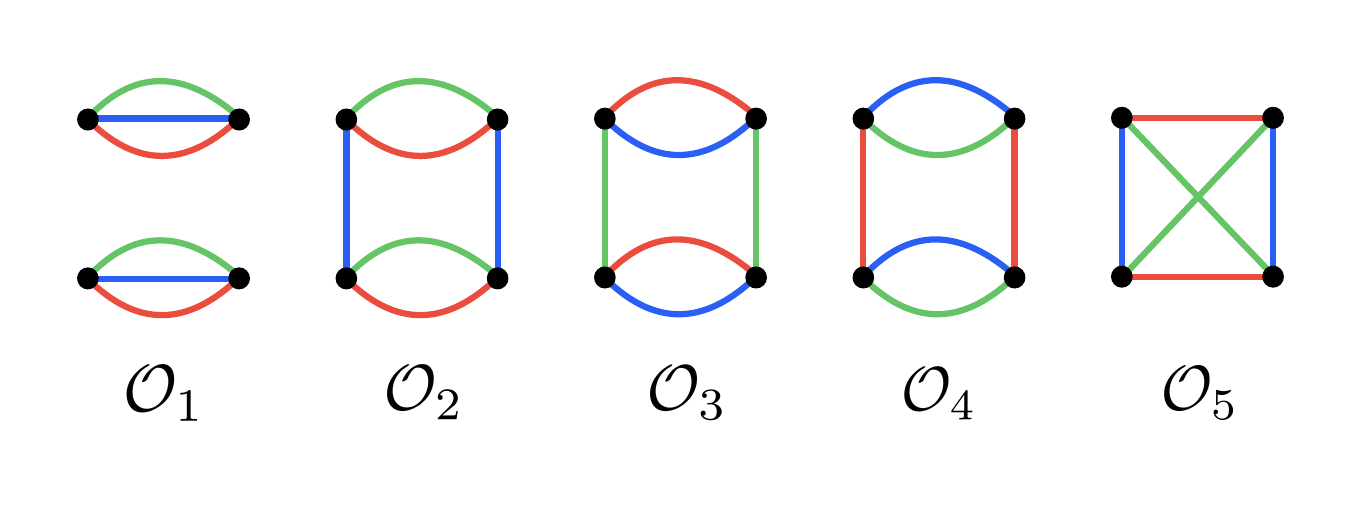}
\caption{The interaction invariants of the quartic $O(N)^3$ model. } 
\label{fig:QuarticInv}
\end{figure}

The quartic homogeneous trifundamental tensor model has $O(N)^3$ symmetry\footnote{The full symmetry group is $O(N)^3/(\mathbb{Z}_2)^2$.} and is formulated in terms of order-3 tensor fields $\phi_A=\phi_{abc}$, where $A=(abc)$ denotes a multi-index with $a,b,c=1,\dots,N$. The model admits 5 independent quartic interaction invariants,
\begin{equation}
\begin{aligned}
& \mathcal{O}_1=\left(\phi_{a b c} \phi_{a b c}\right)^2 \\
& \mathcal{O}_2=\phi_{a_1 b_1 c_1} \phi_{a_1 b_1 c_2} \phi_{a_2 b_2 c_1} \phi_{a_2 b_2 c_2} \\
& \mathcal{O}_3=\phi_{a_1 b_1 c_1} \phi_{a_1 b_2 c_1} \phi_{a_2 b_1 c_2} \phi_{a_2 b_2 c_2} \\
& \mathcal{O}_4=\phi_{a_1 b_1 c_1} \phi_{a_2 b_1 c_1} \phi_{a_1 b_2 c_2} \phi_{a_2 b_2 c_2} \\
& \mathcal{O}_5=\phi_{a_1 b_1 c_1} \phi_{a_1 b_2 c_2} \phi_{a_2 b_1 c_2} \phi_{a_2 b_2 c_1} .
\label{eq:QuartInv}
\end{aligned}
\end{equation}
The invariant $\mathcal{O}_1$ is referred to as the double-trace interaction, $\mathcal{O}_2$, $\mathcal{O}_3$, and $\mathcal{O}_4$ as the pillow interactions, and $\mathcal{O}_5$ as the tetrahedron interaction. See Figure \ref{fig:QuarticInv} for their graphical representations.
The Euclidean action of the model is given by
\begin{equation}\label{eq:4model}
\begin{aligned}
S = \int d^dx \bigg( \frac{1}{2}\partial_{\sigma}\phi_{abc}\partial_\sigma\phi_{abc} + \frac{1}{4!}\sum_{k=1}^{K=5}  \lambda_k \mathcal{O}_k  \bigg)
\end{aligned}
\end{equation}
where $\sigma=1,\dots,d$ denotes the spacetime index and $k=1,\dots,K$ labels the $K=5$ interaction invariants.
 
The algebraic basis elements $e^k_{ABCD}$ are constructed by separating out the field factors and expressing the index contractions in terms of Kronecker deltas. Recall that the coupling tensor $\lambda_{ABCD}$ is chosen to be fully symmetric under permutations of the multi-indices $A,B,C,D$. Accordingly, the basis elements are constructed with the same symmetry. The normalization is chosen such that 
\begin{equation} \label{eq:QuartNorm}
\begin{split}
\lambda_{ABCD} \, \phi_A  \phi_B  \phi_C  \phi_D
= \sum_{k=1}^K \lambda_k  \,  e^k_{ABCD} \,
\phi_A  \phi_B  \phi_C  \phi_D
= \sum_{k=1}^5 \lambda_k \mathcal{O}_k.
\end{split}
\end{equation}
We use the multi-index notation 
$A=(a_1b_1c_1)$, $B=(a_2b_2c_2)$,
$C=(a_3b_3c_3)$, and $D=(a_4b_4c_4)$ 
to show the explicit expressions for basis elements 
\begin{equation}\label{eq:ONNM_basis}
\begin{split}
e^1_{ABCD} &= \frac{1}{s_1} \big( \delta_{a_1a_2}\delta_{b_1b_2}\delta_{c_1c_2}\delta_{a_3a_4}\delta_{b_3b_4}\delta_{c_3c_4} +
\delta_{a_1a_3}\delta_{b_1b_3}\delta_{c_1c_3}\delta_{a_2a_4}\delta_{b_2b_4}\delta_{c_2c_4}
+ \delta_{a_1a_4}\delta_{b_1b_4}\delta_{c_1c_4}\delta_{a_2a_3}\delta_{b_2b_3}\delta_{c_2c_3} \big)\\
e^2_{ABCD} &= \frac{1}{s_2} \big(  \delta_{a_1a_2}\delta_{b_1b_2}\delta_{c_1c_3}\delta_{a_3a_4}\delta_{b_3b_4}\delta_{c_2c_4}+ \delta_{a_1a_2}\delta_{b_1b_2}\delta_{c_1c_4}\delta_{a_3a_4}\delta_{b_3b_4}\delta_{c_2c_3} \\
&+ \delta_{a_1a_3}\delta_{b_1b_3}\delta_{c_1c_2}\delta_{a_2a_4}\delta_{b_2b_4}\delta_{c_3c_4} 
+\delta_{a_1a_3}\delta_{b_1b_3}\delta_{c_1c_4}\delta_{a_2a_4}\delta_{b_2b_4}\delta_{c_2c_3} \\
&+ \delta_{a_1a_4}\delta_{b_1b_4}\delta_{c_1c_2}\delta_{a_2a_3}\delta_{b_2b_3}\delta_{c_3c_4} 
+  \delta_{a_1a_4}\delta_{b_1b_4}\delta_{c_1c_3}\delta_{a_2a_3}\delta_{b_2b_3}\delta_{c_2c_4} \big) \\
e^3_{ABCD} &= \frac{1}{s_3} \big(\delta_{a_1a_2}\delta_{b_1b_3}\delta_{c_1c_2}\delta_{a_3a_4}\delta_{b_2b_4}\delta_{c_3c_4}
+ \delta_{a_1a_2}\delta_{b_1b_4}\delta_{c_1c_2}\delta_{a_3a_4}\delta_{b_2b_3}\delta_{c_3c_4} \\
&+ \delta_{a_1a_3}\delta_{b_1b_2}\delta_{c_1c_3}\delta_{a_2a_4}\delta_{b_3b_4}\delta_{c_2c_4} 
+ \delta_{a_1a_3}\delta_{b_1b_4}\delta_{c_1c_3}\delta_{a_2a_4}\delta_{b_2b_3}\delta_{c_2c_4} \\
&+ \delta_{a_1a_4}\delta_{b_1b_2}\delta_{c_1c_4}\delta_{a_2a_3}\delta_{b_3b_4}\delta_{c_2c_3} 
+ \delta_{a_1a_4}\delta_{b_1b_3}\delta_{c_1c_4}\delta_{a_2a_3}\delta_{b_2b_4}\delta_{c_2c_3} \big)\\
e^4_{ABCD} &= \frac{1}{s_4} \big(\delta_{a_1a_3}\delta_{b_1b_2}\delta_{c_1c_2}\delta_{a_2a_4}\delta_{b_3b_4}\delta_{c_3c_4} 
+\delta_{a_1a_4}\delta_{b_1b_2}\delta_{c_1c_2}\delta_{a_2a_3}\delta_{b_3b_4}\delta_{c_3c_4}  \\
&+ \delta_{a_1a_2}\delta_{b_1b_3}\delta_{c_1c_3}\delta_{a_3a_4}\delta_{b_2b_4}\delta_{c_2c_4} 
+ \delta_{a_1a_4}\delta_{b_1b_3}\delta_{c_1c_3}\delta_{a_2a_3}\delta_{b_2b_4}\delta_{c_2c_4} \\
&+ \delta_{a_1a_2}\delta_{b_1b_4}\delta_{c_1c_4}\delta_{a_3a_4}\delta_{b_2b_3}\delta_{c_2c_3} 
+ \delta_{a_1a_3}\delta_{b_1b_4}\delta_{c_1c_4}\delta_{a_2a_4}\delta_{b_2b_3}\delta_{c_2c_3} \big)\\
e^5_{ABCD} &= \frac{1}{s_5} \big(\delta_{a_1a_2}\delta_{b_1b_3}\delta_{c_1c_4}\delta_{a_3a_4}\delta_{b_2b_4}\delta_{c_2c_3} 
+ \delta_{a_1a_2}\delta_{b_1b_4}\delta_{c_1c_3}\delta_{a_3a_4}\delta_{b_2b_3}\delta_{c_2c_4}  \\
&+ \delta_{a_1a_3}\delta_{b_1b_2}\delta_{c_1c_4}\delta_{a_2a_4}\delta_{b_3b_4}\delta_{c_2c_3} 
+\delta_{a_1a_3}\delta_{b_1b_4}\delta_{c_1c_2}\delta_{a_2a_4}\delta_{b_2b_3}\delta_{c_3c_4}  \\
&+\delta_{a_1a_4}\delta_{b_1b_2}\delta_{c_1c_3}\delta_{a_2a_3}\delta_{b_3b_4}\delta_{c_2c_4} 
+\delta_{a_1a_4}\delta_{b_1b_3}\delta_{c_1c_2}\delta_{a_2a_3}\delta_{b_2b_4}\delta_{c_3c_4} \big).  
\end{split}
\end{equation}
The symmetry factors $s_k$ appearing in \eqref{eq:ONNM_basis}, given by $(s_1,\dots,s_5)=(3,6,6,6,6)$, count the number of distinct products of Kronecker deltas arising from the symmetrization with respect to the multi-indices $A,B,C,D$. The factors $1/s_k$ ensure that the basis elements satisfy the normalization condition \eqref{eq:QuartNorm}. 

\subsubsection{Large-$N$ scalings}

The leading loop-order beta functions arise at one-loop order and are given by (\ref{eq:betaOrg}).\footnote{Explicit expressions for the finite-$N$ beta functions can be found in, for example, \cite{Benedetti:2020sye}.}
Introducing a general rescaling of the coupling constants,
\begin{equation}
\begin{aligned}
\Lambda_1 \coloneq  N^{n(1)} \lambda_1, 
\quad
&&
\Lambda_2 \coloneq  N^{n(2)} \lambda_2, 
\quad
&&
\Lambda_3 \coloneq  N^{n(3)} \lambda_3, 
\quad
&&
\Lambda_4 \coloneq  N^{n(4)} \lambda_4,
\quad
&&
\Lambda_5 \coloneq N^{n(5)} \lambda_5,
\end{aligned}
\end{equation}
and applying the method of Section \ref{sec:TheoryMethod}, we obtain a polyhedron of scalings with 39 vertices. These vertices correspond to 39 distinct large-$N$ scalings for which at least $K=5$ terms in the system of beta functions survive the large-$N$ limit, as described in Section \ref{sec:PolyInt}. Here, we restrict our analysis to the vertex scalings.\footnote{Scalings in the relative interiors of higher-dimensional faces generally admit fewer surviving terms, see Table \ref{tab:PolyTerms}.} The vertex scalings are listed in Tables \ref{tab:QuartVeFPList1} and \ref{tab:QuartVeFPList2}, which, owing to their length, are included in the appendix.

A well-known large-$N$ limit of this model (\ref{eq:4model}) is obtained using the optimal scaling \cite{Carrozza:2015adg,Giombi:2017dtl}, with scaling exponents
\begin{equation} 
\label{eq:phi4Opt}
\begin{aligned}
\big(n_{\text{opt}}(1),n_{\text{opt}}(2),n_{\text{opt}}(3),n_{\text{opt}}(4),n_{\text{opt}}(5)\big) 
=
\bigg(3,2,2,2,\frac{3}{2}\bigg).
\end{aligned}
\end{equation}
This scaling corresponds to a vertex of the polyhedron, and the LP-optimal solution to the exponent conditions coincides with the optimal scaling as shown in \cite{Flodgren:2024utm}. For this model, all admissible scalings satisfy $n(k)\geq n_{\mathrm{opt}}(k)$ for all $k=1,\dots,K=5$. {\it{Consequently, no below-optimal scalings exist in the polyhedron.}}

\subsubsection{Fixed points in $d=4-\epsilon$ at large $N$}
 
To study non-Gaussian fixed points perturbatively, we employ the $\epsilon$-expansion \cite{Wilson:1971dc}, working in $d=4-\epsilon$ dimensions with $0<\epsilon\ll1$. The beta functions acquire a linear term due to the nonzero canonical mass dimension of the quartic couplings, 
\begin{equation}
\beta_k = -\epsilon\lambda_k + \frac{1}{(4\pi)^2}\sum_{l,m=1}^5 C^{lm}_k\lambda_l\lambda_m
\,.
\end{equation}
The introduction of $\epsilon$ does not affect the conditions on the scaling exponents, since the linear term retains its form under the rescaling of the couplings 
\begin{equation}
\beta_{\Lambda_k} = -\epsilon\Lambda_k + \frac{1}{(4\pi)^2}\sum_{l,m=1}^5 C^{lm}_kN^{n(k)-n(l)-n(m)}\Lambda_l\Lambda_m
\,.
\end{equation}
For each vertex scaling, we search for non-Gaussian fixed points by solving the resulting system of equations $\beta_{\Lambda_k}=0$ in the large-$N$ limit. All non-Gaussian fixed points obtained in this work are of Wilson--Fisher type, arising from the balance between the linear and quadratic terms in the beta functions and approaching the Gaussian fixed point as $\epsilon\to0$ \cite{Wilson:1971dc,Jepsen:2023pzm}.

Of the 39 vertex scalings identified, 38 admit real non-Gaussian fixed points, as shown in Tables \ref{tab:QuartVeFPList1} and \ref{tab:QuartVeFPList2}. 
Among these scalings, we obtain a total of 120 real non-Gaussian fixed-point solutions, 38 of which are distinct.\footnote{It is seemingly a coincidence that 38 vertex scalings lead to 38 distinct real non-Gaussian fixed points. It is not a one-to-one relationship between scalings and fixed points as many scalings in Tables \ref{tab:QuartVeFPList1} and \ref{tab:QuartVeFPList2} have multiple fixed points.} We are particularly interested in fixed points that are exclusive to one large-$N$ scaling, as they highlight features of the RG flow that are not captured by the other scaling choices.

In the optimal scaling limit, we recover the 15 real non-Gaussian fixed points known to exist at finite $N$ for $N\geq29$ \cite{Jepsen:2023pzm}, all of which have a vanishing tetrahedron coupling $\Lambda_5$ in the large-$N$ limit. Eight of these fixed points are exclusive to the optimal scaling \eqref{eq:phi4Opt}
(V24 in Table \ref{tab:QuartVeFPList1}). We also identify a new beyond-optimal scaling $(3,2,2,2,4)$, corresponding to V3 in Table \ref{tab:QuartVeFPList1}, which we refer to as a {\bf{near-optimal scaling}}. The near-optimal scaling differs from the optimal scaling only in that the scaling exponent $n(5)$  of the tetrahedron interaction is larger. The two scalings share 7 fixed points, while the remaining 8 fixed points of each scaling form corresponding pairs that differ in the tetrahedron coupling, which vanishes in the optimal scaling limit but takes nonzero values in the near-optimal scaling limit. For example, the optimal scaling has a fixed point $48\pi^2\epsilon(-3,1,1,1,0)$ and the near-optimal one has a corresponding fixed point $48\pi^2\epsilon(-3,1,1,1,12)$. All of the real non-Gaussian fixed points of the optimal and near-optimal scalings are presented in Table \ref{tab:TShort1}.
\begin{table}[h]
  \centering
  \begin{tabular}{|c|c|c|}
    \hline
\textbf{Vertex} &\ $\boldsymbol{\big(n(1), \dots, n(5)\big)}$ & \textbf{Fixed points
$\boldsymbol{(\Lambda_1, \dots, \Lambda_5)}$
} \\ \hline  
Optimal (V24) & (3,2,2,2,$\frac{3}{2}$) & \makecell{(0,1,0,0,0), (0,0,1,0,0), (0,0,0,1,0), \textcolor{magenta}{(-3,1,1,1,0)},\\ \textcolor{magenta}{(-2,0,1,1,0)}, \textcolor{magenta}{(-2,1,0,1,0)}, \textcolor{magenta}{(-2,1,1,0,0)}, \textcolor{magenta}{(-2,1,1,1,0)},\\ (-1,0,0,1,0), (-1,0,1,0,0), \textcolor{magenta}{(-1,0,1,1,0)}, (-1,1,0,0,0),\\ \textcolor{magenta}{(-1,1,0,1,0)}, \textcolor{magenta}{(-1,1,1,0,0)}, (1,0,0,0,0)}  \\ \hline     
Near-optimal (V3) & (3,2,2,2,4) & \makecell{(0,1,0,0,0), (0,0,1,0,0), (0,0,0,1,0), \textcolor{magenta}{(-3,1,1,1,12)},\\ \textcolor{magenta}{(-2,0,1,1,4)}, \textcolor{magenta}{(-2,1,0,1,4)}, \textcolor{magenta}{(-2,1,1,0,4)}, \textcolor{magenta}{(-2,1,1,1,12)},\\ (-1,0,0,1,0), (-1,0,1,0,0), \textcolor{magenta}{(-1,0,1,1,4)}, (-1,1,0,0,0),\\ \textcolor{magenta}{(-1,1,0,1,4)}, \textcolor{magenta}{(-1,1,1,0,4)}, (1,0,0,0,0)} \\ \hline
  \end{tabular}
  \caption{Real non-Gaussian fixed points of the optimal and near-optimal scalings of the quartic $O(N)^3$ model. All fixed point values are to be multiplied by an overall factor of $48\pi^2\epsilon$. Fixed points in \textcolor{magenta}{magenta} are exclusive to one scaling. The vertex names come from Tables \ref{tab:QuartVeFPList1} and \ref{tab:QuartVeFPList2}.} 
  \label{tab:TShort1} 
\end{table}

We identify two additional sets of scalings, each consisting of three scalings related by color permutations. We present them in Table~\ref{tab:TShort2}. The three pillow invariants (see Figure~\ref{fig:QuarticInv}) are related by permutations of the tensor indices, and their corresponding beta functions are therefore identical up to permutations of the pillow couplings $\Lambda_2, \Lambda_3, \Lambda_4$. This allows us to classify scalings according to which pillow interaction is assigned a different scaling exponent from the other two. More precisely, the scalings $(n(1),\dots,n(5))$ of the form
\begin{equation}
\begin{aligned}
(x,y_1,y_2,y_2,z), \qquad
(x,y_2,y_1,y_2,z), \qquad
(x,y_2,y_2,y_1,z),
\end{aligned}
\end{equation}
where $y_1\neq y_2$, give rise to equivalent RG flows up to permutations of the pillow couplings. The three scalings differ only in which pillow interaction is distinguished from the other two.

Based on this equivalence, we identify two sets of scalings: $\{\text{V15},\text{V26},\text{V35}\}$ and $\{\text{V4},\text{V9},\text{V18}\}$ whose names come from Tables \ref{tab:QuartVeFPList1} and \ref{tab:QuartVeFPList2}. The fixed points of these scalings are presented in Table \ref{tab:TShort2}. The first set admits two fixed points exclusive to this set of scalings, both with a vanishing tetrahedron coupling. Similarly, the second set admits two fixed points exclusive to that set, both with nonzero tetrahedron couplings. The two sets share 5 additional fixed points. As in the comparison between the optimal and near-optimal scalings, the two scaling sets differ only in the scaling exponent $n(5)$ of the tetrahedron interaction. We observe that the scalings in the second set admit fixed points with nonzero tetrahedron couplings despite having a higher-than-optimal value of $n(5)$. 
\begin{table}[h]
  \centering
  \begin{tabular}{|c|c|c|}
    \hline 
 \textbf{Vertex} & $\boldsymbol{\big(n(1), \dots, n(5)\big)}$ & \textbf{Fixed points} 
 $\boldsymbol{(\Lambda_1, \dots, \Lambda_5)}$
 \\ \hline  \hline
V35 & $(3,2,2,4,\frac{5}{2})$ & \makecell{ (0,0,1,0,0), (0,1,0,0,0), \textcolor{magenta}{(-2,1,1,4,0)}, (-1,0,1,0,0), \\ (-1,1,0,0,0), \textcolor{magenta}{(-1,1,1,4,0)}, (1,0,0,0,0) } \\ \hline 
V15 & $(3,2,4,2,\frac{5}{2})$ & \makecell{(0,0,0,1,0), (0,1,0,0,0), \textcolor{magenta}{(-2,1,4,1,0)}, (-1,0,0,1,0), \\ (-1,1,0,0,0), \textcolor{magenta}{(-1,1,4,1,0)}, (1,0,0,0,0)} \\ \hline    
V26 & $(3,4,2,2,\frac{5}{2})$ & \makecell{ (0,0,0,1,0), (0,0,1,0,0), \textcolor{magenta}{(-2,4,1,1,0)}, (-1,0,0,1,0), \\ (-1,0,1,0,0), \textcolor{magenta}{(-1,4,1,1,0)}, (1,0,0,0,0)} \\ \hline 
\hline
 V4 & (3,2,2,4,4) & \makecell{(0,0,1,0,0), (0,1,0,0,0), \textcolor{magenta}{(-2,1,1,4,4)}, (-1,0,1,0,0), \\ (-1,1,0,0,0), \textcolor{magenta}{(-1,1,1,4,4)},(1,0,0,0,0)} \\ \hline 
 V9 & (3,2,4,2,4) & \makecell{(0,0,0,1,0), (0,1,0,0,0), \textcolor{magenta}{(-2,1,4,1,4)}, (-1,0,0,1,0), \\ (-1,1,0,0,0), \textcolor{magenta}{(-1,1,4,1,4)}, (1,0,0,0,0)} \\ \hline     
 V18 & (3,4,2,2,4) & \makecell{ (0,0,0,1,0), (0,0,1,0,0), \textcolor{magenta}{(-2,4,1,1,4)}, (-1,0,0,1,0), \\ (-1,0,1,0,0), \textcolor{magenta}{(-1,4,1,1,4)}, (1,0,0,0,0)} \\ \hline  
  \end{tabular}
  \caption{Real non-Gaussian fixed points for two sets of scalings of the quartic $O(N)^3$ model. All fixed point values are to be multiplied by an overall factor of $48\pi^2\epsilon$. Fixed points in \textcolor{magenta}{magenta} are exclusive to one scaling. The vertex names come from Tables \ref{tab:QuartVeFPList1} and \ref{tab:QuartVeFPList2}.}
  \label{tab:TShort2}
\end{table}

In our analysis, we have restricted our attention to fixed points with real coupling constants. Complex fixed points have been studied extensively in the quartic $O(N)^3$ tensor model. For instance, the conventional melonic fixed points involve complex pillow and double-trace couplings \cite{Giombi:2017dtl}. Complex fixed points also arise through fixed-point collisions at finite $N$, whereby pairs of real fixed points become complex as $N$ decreases below certain critical values \cite{Jepsen:2023pzm}. They have also been investigated in long-range versions of the quartic tensor model \cite{Benedetti:2019eyl,Benedetti:2020sye}. Our aim here, however, is to investigate the extent to which non-optimal large-$N$ scalings can give rise to previously unknown real non-Gaussian fixed points.

\subsubsection{RG stability of fixed points in $d=4-\epsilon$}

The stability of a fixed point $\Lambda^{\mathrm{FP}}$ under the RG flow is determined by the eigenvalues of the stability matrix evaluated at that fixed point,
\begin{equation}
\begin{aligned}
S_{kl} = \left.\frac{\partial \beta_{\Lambda_k}}{\partial \Lambda_l}\right|_{\Lambda=\Lambda^{\mathrm{FP}}}.
\end{aligned}
\end{equation}
The Gaussian fixed point at the origin is UV-stable, i.e. UV-attractive in all 5 coupling directions, with stability eigenvalues $(-\epsilon,-\epsilon,-\epsilon,-\epsilon,-\epsilon)$, which follows directly from the linear terms in the beta functions.

In contrast, all 38 distinct real non-Gaussian fixed points are saddle points of the RG flow. Saddle points are unstable as they exhibit both attractive and repulsive directions, thus being neither UV-stable nor IR-stable. Their eigenvalue spectra belong to the set
\begin{equation}
\begin{aligned}
\{&(-\epsilon,\epsilon,\epsilon,\epsilon,\epsilon),
(-\epsilon,-\epsilon,\epsilon,\epsilon,\epsilon),(-\epsilon,-\epsilon,-\epsilon,\epsilon,\epsilon),
(-\epsilon,-\epsilon,-\epsilon,-\epsilon,\epsilon)\}.
\end{aligned}
\end{equation}
For all scalings listed in Tables \ref{tab:TShort1} and \ref{tab:TShort2}, the eigenvalues of the stability matrix are independent of the tetrahedron coupling $\Lambda_5$. Consequently, the newly identified fixed points with nonzero tetrahedron coupling have the same stability spectra as their counterparts with vanishing tetrahedron couplings and are therefore also saddle points.


\subsubsection{Sign properties of invariants} 
\label{sec:QuartBoundPot}

Whether the potential
\begin{equation}
\begin{aligned}
V(\phi) = \frac{1}{4!}\sum_{k=1}^5  \lambda_k \mathcal{O}_k 
\end{aligned}
\end{equation}
is bounded from below at a fixed point is most readily assessed when the contributing interaction invariants are sign-definite. An invariant is positive definite if $\mathcal{O}(\phi)>0$ for all $\phi\neq 0$, whereas a positive semidefinite invariant satisfies $\mathcal{O}(\phi)\geq 0$ for all $\phi$. A potential consisting of a single interaction invariant $\mathcal{O}_i$ with a positive coupling $\lambda_i>0$ is bounded from below if the invariant is positive semidefinite.  If the invariant is positive definite, 
the potential is strictly positive for all nonzero field configurations $\phi$. If, instead, the invariant is positive semidefinite but not positive definite, the potential vanishes along certain nontrivial directions in field space.

In the quartic model, both the double-trace and the three pillow interactions are positive definite  \cite{Carrozza:2015adg}. This can be demonstrated by expressing the invariants in terms of Gram matrices. A Gram matrix is a matrix of the form $M^\dagger M$ for some matrix $M$. If $M$ is real, this reduces to $M^TM$. Gram matrices are positive semidefinite by construction. A real symmetric $N \times N$ matrix $S$ is positive semidefinite if $v^T S v \geq 0$ for any $v \in \mathbb{R}^N$. 

Defining the $N^2\times N$ matrix $Y_{(ab),c}=\phi_{abc}$, we obtain the $N\times N$ Gram matrix $C=Y^TY$. Here, the tensor indices $a$ and $b$ are combined into a single row index $(ab)$, which ranges from $1$ to $N^2$. Analogous constructions yield the Gram matrices $A$ and $B$ associated with the other two tensor indices. Explicitly, the three Gram matrices are given by
\begin{equation} 
\label{eq:matABC}
\begin{aligned}
A_{aa'} &\coloneq \phi_{abc}\phi_{a'bc}, \\
B_{bb'} &\coloneq \phi_{abc}\phi_{ab'c}, \\
C_{cc'} &\coloneq \phi_{abc}\phi_{abc'}.
\end{aligned}
\end{equation}
We can express the double-trace invariant and the first pillow invariant as
\begin{equation}
\begin{aligned}
\mathcal{O}_1 &=  \left(\phi_{a b c} \phi_{a b c}\right)^2 = (C_{cc})^2 = (\Tr(C))^2 \\
\mathcal{O}_2 &= \phi_{a_1 b_1 c_1} \phi_{a_1 b_1 c_2} \phi_{a_2 b_2 c_1} \phi_{a_2 b_2 c_2} = C_{c_1c_2}C_{c_1c_2} = \Tr(C^2).
\end{aligned}
\end{equation}
Similarly, the remaining pillow invariants $\mathcal{O}_3$ and $\mathcal{O}_4$ can be expressed as $\Tr(B^2)$ and $\Tr(A^2)$, respectively. The double-trace invariant can be expressed in terms of any of the three Gram matrices, since 
\begin{equation}
\Tr(A)=\Tr(B)=\Tr(C)=\|\phi\|^2.
\end{equation}

For any nonzero field configuration $\phi$, the Gram matrices \eqref{eq:matABC} have strictly positive traces and are therefore nonzero. Since they are positive semidefinite, the traces of their squares, e.g. $\Tr(C^2)$, are also strictly positive. Consequently, the double-trace and the three pillow invariants are positive definite. In contrast, the tetrahedron invariant is sign-indefinite for $N\geq3$ \cite{Carrozza:2015adg,Klebanov:2018fzb}. The sign-definiteness of the 5 quartic invariants is summarized in Table \ref{tab:5Sign}.

\begin{table}[h]
  \centering
  \begin{tabular}{|l|c|c|}
    \hline
    \textbf{Invariant} & \textbf{Alternative form} & \textbf{Sign-definiteness} \\ \hline
    $\mathcal{O}_1 \text{(double-trace)}$ & $(\Tr(C))^2$ & PD \\ \hline
    $\mathcal{O}_2 \text{(pillow)}$ & $\Tr(C^2)$ & PD \\ \hline
    $\mathcal{O}_3 \text{(pillow)}$ & $\Tr(B^2)$ & PD\\ \hline
    $\mathcal{O}_4 \text{(pillow)}$ & $\Tr(A^2)$ & PD \\ \hline
    $\mathcal{O}_5=T \text{(tetrahedron)}$ & - & Indefinite for $N \geq 3$ \\ \hline
  \end{tabular}
  \caption{Sign-definiteness of the 5 invariants of the $O(N)^3$-symmetric $\phi^4$ model. PD stands for positive definite. 
  }
  \label{tab:5Sign}
\end{table}

At fixed points with a vanishing tetrahedron coupling and nonnegative double-trace and pillow couplings, the potential is necessarily bounded from below. In the absence of the tetrahedron interaction, nonnegativity of all 4 remaining couplings is, however, a sufficient but not a necessary condition for boundedness of the potential. We can often find less restrictive sufficient conditions for boundedness using the Cauchy-Schwarz inequality $(\Tr(C))^2\leq N\Tr(C^2)$, as employed in \cite{Jepsen:2023pzm}. 
Establishing boundedness from below at fixed points with a nonzero tetrahedral coupling is more involved.


\subsection{$\phi^6$ theory}

The sextic order-3 tensor field theory with $O(N)^3/(\mathbb{Z}_2)^2$ symmetry admits 16 independent sextic interaction invariants. By imposing additional invariance under permutations of the three tensor indices (colors), invariants related by color permutations are combined into a single interaction, reducing the number of independent interactions to $K=8$. The resulting model has global symmetry $(O(N)^3/(\mathbb{Z}_2)^2)\rtimes S_3$, but we will still refer to it as $O(N)^3$ symmetric. The 8 color-permutation-invariant interactions are given by
\begin{equation}
\begin{aligned} 
\label{eq:SexticInvO}
 \mathcal{O}_1 &=  \phi_{a_1 b_1 c_1} \phi_{a_1 b_2 c_2} \phi_{a_2 b_1 c_2} \phi_{a_3 b_3 c_1} \phi_{a_3 b_2 c_3} \phi_{a_2 b_3 c_3} \\
\mathcal{O}_2 &=  \phi_{a_1 b_1 c_1} \phi_{a_1 b_2 c_2} \phi_{a_2 b_2 c_3} \phi_{a_2 b_3 c_1} \phi_{a_3 b_3 c_2} \phi_{a_3 b_1 c_3} \\
 \mathcal{O}_3 &= \frac{1}{3}\left(\phi_{a_1 b_1 c_1} \phi_{a_2 b_1 c_1} \phi_{a_1 b_2 c_2} \phi_{a_2 b_2 c_3} \phi_{a_3 b_3 c_2} \phi_{a_3 b_3 c_3}+\phi_{a_1 b_1 c_1} \phi_{a_1 b_2 c_1} \phi_{a_2 b_1 c_2} \phi_{a_2 b_2 c_3} \phi_{a_3 b_3 c_2} \phi_{a_3 b_3 c_3}\right. \\
& \left.+\phi_{a_1 b_1 c_1} \phi_{a_2 b_1 c_1} \phi_{a_1 b_2 c_2} \phi_{a_2 b_3 c_2} \phi_{a_3 b_2 c_3} \phi_{a_3 b_3 c_3}\right) \\
 \mathcal{O}_4 &= \frac{1}{3}\left(\phi_{a_1 b_1 c_1} \phi_{a_1 b_1 c_2} \phi_{a_2 b_2 c_2} \phi_{a_2 b_2 c_3} \phi_{a_3 b_3 c_3} \phi_{a_3 b_3 c_1}+\phi_{a_1 b_1 c_1} \phi_{a_2 b_1 c_1} \phi_{a_2 b_2 c_2} \phi_{a_3 b_2 c_2} \phi_{a_3 b_3 c_3} \phi_{a_1 b_3 c_3}\right. \\
& \left.+\phi_{a_1 b_1 c_1} \phi_{a_1 b_2 c_1} \phi_{a_2 b_2 c_2} \phi_{a_2 b_3 c_2} \phi_{a_3 b_3 c_3} \phi_{a_3 b_1 c_3}\right) \\
 \mathcal{O}_5 &=  \frac{1}{3}\left(\phi_{a_1 b_1 c_1} \phi_{a_1 b_2 c_2} \phi_{a_2 b_1 c_2} \phi_{a_3 b_2 c_1} \phi_{a_2 b_3 c_3} \phi_{a_3 b_3 c_3}+\phi_{a_1 b_1 c_1} \phi_{a_2 b_1 c_2} \phi_{a_1 b_2 c_2} \phi_{a_2 b_3 c_1} \phi_{a_3 b_2 c_3} \phi_{a_3 b_3 c_3}\right. \\
& \left.+\phi_{a_1 b_1 c_1} \phi_{a_2 b_2 c_1} \phi_{a_2 b_1 c_2} \phi_{a_1 b_2 c_3} \phi_{a_3 b_3 c_2} \phi_{a_3 b_3 c_3}\right) \\
 \mathcal{O}_6 &=  \phi_{a b c} \phi_{a b c} \phi_{a_1 b_1 c_1} \phi_{a_1 b_2 c_2} \phi_{a_2 b_1 c_2} \phi_{a_2 b_2 c_1} \\
 \mathcal{O}_7 &= \frac{1}{3} \phi_{a b c} \phi_{a b c}\left(\phi_{a_1 b_1 c_1} \phi_{a_1 b_1 c_2} \phi_{a_2 b_2 c_1} \phi_{a_2 b_2 c_2}+\phi_{a_1 b_1 c_1} \phi_{a_2 b_1 c_1} \phi_{a_1 b_2 c_2} \phi_{a_2 b_2 c_2}+\phi_{a_1 b_1 c_1} \phi_{a_1 b_2 c_1} \phi_{a_2 b_1 c_2} \phi_{a_2 b_2 c_2}\right) \\
 \mathcal{O}_8 &= \left(\phi_{a b c} \phi_{a b c}\right)^3.
\end{aligned} 
\end{equation}

\begin{figure}[htbp]
    \centering
    \includegraphics[width=0.9\textwidth]{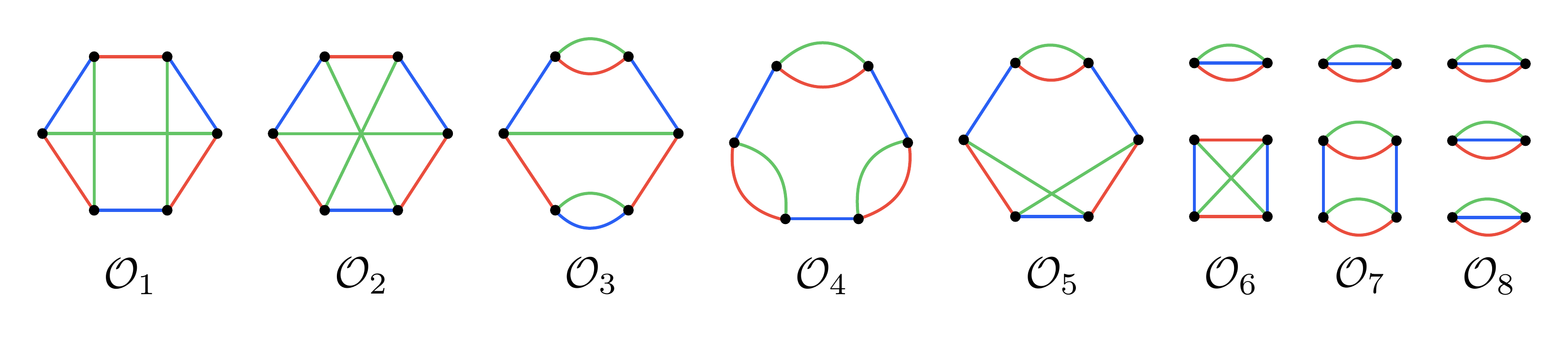}
\caption{The 
interaction invariants
of the sextic $O(N)^3$ model. For each of the invariants $\mathcal{O}_3$, $\mathcal{O}_4$, $\mathcal{O}_5$, and $\mathcal{O}_7$, only one representative graph is shown. Each of these invariants is defined as the average of the three color-permuted versions of the corresponding graph, as given in (\ref{eq:SexticInvO}).}
\label{fig:SexticInv}
\end{figure}

The graphical representations of these invariants are shown in Figure \ref{fig:SexticInv}. The invariants $\mathcal{O}_1$ and $\mathcal{O}_2$ are referred to as the \textbf{prism} and the \textbf{wheel}, respectively. The relation between the interaction invariants and the corresponding algebraic basis elements is given in Appendix \ref{App:SexticAlgBase}.
The Euclidean action of the model is given by
\begin{equation}
\begin{aligned}
S = \int d^dx \bigg(
\frac{1}{2}\partial_{\sigma}\phi_{abc}
\,
\partial_{\sigma}\phi_{abc} + \frac{1}{6!}\sum_{k=1}^8 \lambda_k\mathcal{O}_k
\bigg).
\end{aligned}
\end{equation}

\subsubsection{Large-$N$ scalings}

Unlike the quartic model, the sextic model has two well-known large-$N$ scalings. The first is the \textbf{optimal scaling}, obtained using the Carrozza--Tanasa method \cite{Carrozza:2015adg}, which is given by
\begin{equation}
\begin{aligned}
\big(n_{\text{opt}}(1),\dots,n_{\text{opt}}(8)\big) = \bigg(3,3,4,4,\frac{7}{2},\frac{9}{2},5,6\bigg).
\end{aligned}
\end{equation}
The second is the \textbf{prismatic scaling}, which is given by
\begin{equation}
\begin{aligned}
\big(n_{\text{prism}}(1),\dots,n_{\text{prism}}(8)\big) = (3,5,4,5,4,5,5,7). 
\end{aligned}
\end{equation}
The prismatic scaling was introduced in \cite{Giombi:2018qgp} and is chosen such that ``all beta functions retain non-vanishing quadratic terms in the large-$N$ limit'', while assigning the prism interaction its optimal scaling exponent, $n_{\text{opt}}(1)=3$. 

The general expression for the leading loop-order beta functions is given by (\ref{eq:SexticBeta0}). Substituting the decomposition $\lambda_{ABCDEF}=\lambda_k e^k_{ABCDEF}$, with $k=1,\dots,8$, and performing the index contractions, we obtain the finite-$N$ beta functions. Introducing a general rescaling of the coupling constants,
\begin{equation}
\begin{aligned}
\Lambda_1 \coloneq N^{n(1)}\lambda_1
\,, 
&& \cdots 
\,,
&& \Lambda_8 \coloneq N^{n(8)}\lambda_8, 
\end{aligned}
\end{equation}
we apply the method of Section \ref{sec:TheoryMethod} to determine the full set of admissible large-$N$ scalings.

The resulting polyhedron of scalings has 1568 vertices, 415 of which  correspond to beyond-optimal scalings, including both the optimal and prismatic scalings. Each of the remaining 1153 vertices has at least one scaling exponent below its corresponding optimal value. We can further classify the beyond-optimal vertices according to which scaling exponents retain their optimal values. For each scaling exponent, the number of beyond-optimal vertices at which it takes its optimal value is given in Table \ref{tab:scalingcounts}. 
\begin{table}[h]
  \centering
  \renewcommand{\arraystretch}{1.5}
  \begin{tabular}{|c|c|c|c|c|c|c|c|}
    \hline
    $\boldsymbol{n(1)}$ & $\boldsymbol{n(2)}$ & $\boldsymbol{n(3)}$ & $\boldsymbol{n(4)}$ &
    $\boldsymbol{n(5)}$ & $\boldsymbol{n(6)}$ & $\boldsymbol{n(7)}$ & $\boldsymbol{n(8)}$ \\ \hline
    8 & 37 & 42 & 110 & 3 & 23 & 70 & 79 \\ \hline
  \end{tabular}
  \caption{The number of beyond-optimal vertices for which each scaling exponent has its optimal value.}
  \label{tab:scalingcounts}
\end{table}
For example, only 8 vertices satisfy $n(1)=n_{\text{opt}}(1)$, whereas 37 vertices satisfy $n(2)=n_{\text{opt}}(2)$. These subsets of vertices are not mutually exclusive. In particular, the optimal scaling belongs to all 8 subsets.

\subsubsection{Fixed points in $d=3-\epsilon$ at large $N$}

In $d=3-\epsilon$ dimensions, the leading loop-order beta functions of the sextic model are given by
\begin{equation}
\begin{aligned}
\beta_k = -2\epsilon \lambda_k + \frac{1}{(8\pi)^2}\sum_{l,m=1}^8 C^{lm}_k\lambda_l\lambda_m 
\,.
\end{aligned}
\end{equation}
For each of the 415 beyond-optimal and 1153 below-optimal scalings, we search for real non-Gaussian fixed points of the rescaled beta functions
\begin{equation}
\beta_{\Lambda_k} = -2\epsilon\Lambda_k + \frac{1}{(8\pi)^2}\sum_{l,m=1}^8 C^{lm}_kN^{n(k)-n(l)-n(m)}\Lambda_l\Lambda_m
\,,
\end{equation}
in the limit $N\to\infty$. Of the 415 beyond-optimal scalings, only the 8 for which the prism interaction is scaled optimally, i.e. $n(1)=n_{\text{opt}}(1)$, admit real non-Gaussian fixed points. These scalings and their corresponding fixed points are listed in Table \ref{tab:8prism}.
\begin{table}[h]
  \centering
  \renewcommand{\arraystretch}{1.5}
  \begin{tabular}{|c|c|c|}
    \hline
    \textbf{Vertex}  & $\boldsymbol{\big(n(1), \dots, n(8)\big)}$ & \textbf{Fixed point
    $\boldsymbol{(\Lambda_1, \dots,  \Lambda_8)}$
    } 
    \\ \hline  
  W1 (Prismatic)
 & (3, 5, 4, 5, 4, 5, 5, 7) & (1, -42, 6, 54, -12, 6, 3, 84) \\ \hline
W2 (Optimal)
& (3, 3, 4, 4, $\frac{7}{2}$, $\frac{9}{2}$, 5, 6) & (1, 0, 6, 0, 0, 0, 3, 0) \\ \hline
  W3 (Near-opt.)
  & (3, $\frac{9}{2}$, 4, 4, $\frac{7}{2}$, $\frac{9}{2}$, 5, 6) & (1, 0, 6, 0, 0, 0, 3, 0) \\ \hline
  W4  & (3, 3, 4, 5, 4, $\frac{9}{2}$, 5, 6) & (1, 0, 6, 54, -12, 0, 3, 0) \\ \hline
  W5   & (3, 3, 4, 5, 4, 5, 5, 6) & (1, 0, 6, 54, -12, 6, 3, 0) \\ \hline
  W6  & (3, 5, 4, 4, 4, 5, 5, 7) & (1, -42, 6, 0, -12, 6, 3, 84) \\ \hline
  W7   & (3, $\frac{7}{2}$, 4, 4, 4, 5, 5, 7) & (1, 0, 6, 0, -12, 6, 3, 84) \\ \hline
  W8  & (3, $\frac{7}{2}$, 4, 5, 4, 5, 5, 7) & (1, 0, 6, 54, -12, 6, 3, 84) \\ \hline   
  \end{tabular}
\caption{The 8 beyond-optimal vertex scalings of the $O(N)^3$ sextic model that admit real non-Gaussian fixed points. All fixed point values are to be multiplied by an overall factor of $11520\pi^2\epsilon$.}
  \label{tab:8prism}
\end{table}

The 8 vertices include the {\bf{prismatic scaling}} (W1), the {\bf{optimal scaling}} (W2), and a scaling that we refer to as {\bf{near-optimal}} (W3), which differs from the optimal scaling only in that the scaling exponent $n(2)$ of the wheel interaction is larger. Each of the 8 scalings admits exactly one real non-Gaussian fixed point. Of these 8 fixed-point solutions, 7 are distinct, since the optimal and near-optimal scalings yield identical fixed-point coordinates, previously obtained in \cite{Jepsen:2023pzm,Fraser-Taliente:2024rql,Gaetan:2026bwm}.\footnote{This fixed point is also referred to in the literature as the prismatic fixed point. Here, we reserve this terminology for the fixed point obtained under the prismatic scaling.}

The {\bf{prismatic fixed point}} obtained under the prismatic scaling (W1) has nonzero values for all 8 couplings \cite{Giombi:2018qgp}. In contrast, each of the remaining 6 distinct fixed points from the scalings W3, ..., W8 has at least one vanishing coupling. Notably, all 6 can be obtained from the prismatic fixed point by setting certain couplings to zero while leaving the remaining coupling values unchanged.\footnote{The two wheelic fixed points reported in \cite{Jepsen:2023pzm,Fraser-Taliente:2024rql,Gaetan:2026bwm} arise upon including four-loop contributions to the beta functions in the optimal scaling limit and therefore do not appear at the perturbative order considered here.}

Although the below-optimal scalings are not guaranteed to admit a $1/N$ expansion of the Feynman amplitudes, as discussed in Section~\ref{sec:PolyInt}, we can nevertheless investigate the fixed-point structure of their beta functions at leading perturbative order in the limit $N\to\infty$. We restrict our analysis to leading perturbative order, corresponding to two-loop order for the sextic model. Beyond two-loop order, the interplay between the large-$N$ and $\epsilon$ expansions must be taken into account. For example, under the prismatic scaling, divergent terms appear in the four-loop beta functions as $N\rightarrow \infty$ at fixed $\epsilon$. These divergences can be avoided by an appropriate simultaneous scaling of $\epsilon$ with $N$ \cite{Jepsen:2023pzm}.\footnote{Despite the higher-loop divergences of the beta functions under the prismatic scaling, the leading large-$N$ anomalous dimension of $\phi$ at the fixed points obtained under both the prismatic and optimal scalings receives contributions solely from the prism interaction at the considered perturbative order \cite{Giombi:2018qgp,Jepsen:2023pzm}. Thus, the anomalous scaling of the two-point function is governed by the prism interaction in both cases. For the prismatic fixed point, the dominance of diagrams generated by the prism interaction has also been established to all orders in perturbation theory \cite{Prakash:2019zia}.} Whether the other below-optimal scalings admit well-defined large-$N$ beta functions at higher loop orders and a $1/N$ expansion of the Feynman amplitudes remains to be investigated.

Of the 1153 below-optimal vertex scalings, 837 admit at least one non-Gaussian fixed point. Among these 837 scalings, we obtain a total of 1681 non-Gaussian fixed-point solutions, of which 383 are distinct. Of these 383 distinct fixed points, 151 are real, many of them being shared by several scalings. Three of these 151 fixed points coincide with fixed points obtained under beyond-optimal scalings, namely the fixed point shared by W2 and W3, and the two fixed points associated with W4 and W5. Thus, {\it{the below-optimal scalings yield}} 148 {\it{distinct real non-Gaussian fixed points not found among the beyond-optimal vertex scalings}}, bringing the total number of distinct real non-Gaussian fixed points across the two categories to 155.

\subsubsection{RG stability of fixed points in $d=3-\epsilon$}

The Gaussian fixed point at the origin is UV-attractive in all 8 coupling directions, with stability eigenvalues
\begin{equation}
\begin{aligned}
\epsilon(-2,-2,-2,-2,-2,-2,-2,-2),
\end{aligned}
\end{equation}
which follows directly from the linear terms in the beta functions.

For the 8 beyond-optimal scalings listed in Table \ref{tab:8prism}, the eigenvalues of the stability matrix depend only on the prism coupling $\Lambda_1$ and are given by 
\begin{equation}
\begin{aligned}
\left(-2\epsilon,-2\epsilon,-2\epsilon,-2\epsilon,-2\epsilon,
\frac{\Lambda_1-2880\pi^2\epsilon}{1440\pi^2},
\frac{\Lambda_1-5760\pi^2\epsilon}{2880\pi^2},
\frac{\Lambda_1-5760\pi^2\epsilon}{2880\pi^2}\right).
\end{aligned}
\end{equation}
Since the prism coupling takes the same value at all the fixed points as in Table \ref{tab:8prism}, their stability spectra are identical. Consequently, all 7 distinct real non-Gaussian fixed points obtained under the beyond-optimal scalings are saddle points of the RG flow, with eigenvalue spectrum
\begin{equation}\label{eq:ep53}
\begin{aligned}
\epsilon(-2,-2,-2,-2,-2,2,2,6).
\end{aligned}
\end{equation}

The 151 distinct real non-Gaussian fixed points obtained under the below-optimal scalings are likewise saddle points of the RG flow. Their eigenvalue spectra belong to the set
\begin{equation} \label{eq:ep17}
\begin{aligned}
\bigg\{
&\epsilon(-2,-2,-2,-2,-2,2,2,6), 
\epsilon\bigg(-2,-2,-2,-2,-2,-\frac{2}{3},-\frac{2}{3},2\bigg), 
\epsilon\bigg(-2,-2,-2,-\frac{2}{3},2,2,2,\frac{22}{3}\bigg), \\
&\epsilon\bigg(-2,-2,-2,-2,-\frac{2}{3},\frac{2}{3},\frac{2}{3},2\bigg), 
\epsilon\bigg(-2,-2,-\frac{2}{3},-\frac{2}{3},\frac{2}{3},2,2,2\bigg), 
\epsilon\bigg(-2,-2,\frac{2}{3},\frac{2}{3},2,2,\frac{10}{3},6\bigg), \\
&\epsilon\bigg(-2,\frac{2}{3},2,2,2,2,\frac{10}{3},\frac{22}{3}\bigg)
\bigg\}.
\end{aligned}
\end{equation}
{\it{Thus, none of the real non-Gaussian fixed points identified under either the beyond-optimal or the below-optimal scalings is fully IR- or UV-attractive at the perturbative loop-order considered.}} The beyond-optimal fixed points all have 5 UV-attractive and 3 IR-attractive couplings directions, shown by \eqref{eq:ep53}, while the below-optimal fixed points have between 1 and 7 IR-attractive directions, shown by \eqref{eq:ep17}.

\subsubsection{Sign properties of invariants} \label{sec:phi6BD}

In the quartic model, establishing boundedness from below of the potential was facilitated by the fact that 4 of the 5 interaction invariants are positive definite (see Table \ref{tab:5Sign}). To investigate it for the massless sextic potential, we consider real tensor fields $\phi_{abc}$ and examine the sign-definiteness of each of the 8 sextic invariants.

For $N=1$, all 8 interaction invariants \eqref{eq:SexticInvO} presented in Figure \ref{fig:SexticInv} reduce to the same monomial, $\mathcal{O}_k=(\phi_{111})^6$, and are therefore positive definite since $(\phi_{111})^6>0$ for $\phi_{111}\neq0$. For any $N\geq2$, setting $\phi_{111}=1$ and all other field components to zero yields $\mathcal{O}_k=1$ for all 8 invariants. Consequently, to establish that an invariant is sign-indefinite for $N\geq2$, it suffices to identify a field configuration $\phi$ for which $\mathcal{O}_k(\phi)<0$.

As in the quartic model, we investigate the sign-definiteness of several interaction invariants by expressing them in terms of Gram matrices. In addition to being positive semidefinite, Gram matrices are Hermitian and hence have real eigenvalues. A Hermitian matrix is positive semidefinite if and only if all its eigenvalues are nonnegative, i.e. $\nu_i \geq 0$, and positive definite if and only if all its eigenvalues are strictly positive.

In addition to the $N\times N$ Gram matrices $A$, $B$, and $C$ defined in \eqref{eq:matABC}, we introduce the three $N^2\times N^2$ Gram matrices

\begin{equation}
\begin{aligned}
&\tilde{A}_{(bc),(b'c')} \coloneq \phi_{abc}\phi_{ab'c'} \\ 
&\tilde{B}_{(ac),(a'c')} \coloneq \phi_{abc}\phi_{a'bc'} \\ 
&\tilde{C}_{(ab),(a'b')} \coloneq \phi_{abc}\phi_{a'b'c}. \\ 
\end{aligned} \label{eq:matGGG}
\end{equation}
As before, the notation $(ab)$ denotes the combination of two tensor indices $a$ and $b$ into a single row or column index ranging from $1$ to $N^2$.

All six Gram matrices $A, B, C, \tilde{A}, \tilde{B}, \tilde{C}$ are real, symmetric, and positive semidefinite, with nonnegative eigenvalues. Furthermore, all of them have rank at most $N$. To see this, consider the $N\times N^2$ matrix $Z_{a,(bc)}=\phi_{abc}$, in terms of which 
\begin{equation}
\label{eq:AandtildeA}
\begin{aligned}
A = Z Z^T 
\,,
\quad 
&& \tilde{A} = Z^T Z.
\end{aligned} 
\end{equation}
It follows that $\operatorname{rank}(A)=\operatorname{rank}(\tilde{A})=\operatorname{rank}(Z)\leq N$. Analogous relations hold for the remaining two pairs of Gram matrices. In the following, we use these matrices to rewrite several of the 8 interaction invariants \eqref{eq:SexticInvO} and investigate their sign-definiteness.

\paragraph{The prism invariant.}
$\mathcal{O}_1$ can be expressed as the squared norm of the order-3 tensor
\begin{equation} \label{eq:sigma}
\begin{aligned}
\sigma_{abc} = \phi_{ab_1c_1}\phi_{a_1bc_1}\phi_{a_1b_1c},
\end{aligned}
\end{equation}
such that
\begin{equation} \label{eq:O1PSD}
\begin{aligned}
\mathcal{O}_1 = \sigma_{abc}\sigma_{abc} = \|\sigma\|^2 \geq 0.
\end{aligned}
\end{equation}
The prism invariant is therefore positive semidefinite for all $N\geq 1$. Although the prism invariant is sometimes described in the literature as positive definite, e.g. in \cite{Giombi:2018qgp}, there exist nonzero field configurations for which $\sigma_{abc}=0$ for $N\geq 2$. We provide anexplicit example for $N=2$ in Appendix~\ref{App:O1CE}, which can be readily extended to arbitrary $N\geq 2$. {\it{Hence, the prism invariant is positive semidefinite for $N\geq 2$.}}

\paragraph{The wheel invariant.} 
$\mathcal{O}_2$ can be expressed in terms of the Gram matrix $\tilde{A}$, defined in \eqref{eq:matGGG}, as
\begin{equation} \label{eq:O2TTR}
\begin{aligned}
\mathcal{O}_2 = \Tr\big((\tilde{A}^{T_c})^3\big),
\end{aligned}
\end{equation}
where $T_c$ denotes the partial transpose with respect to the $c$-index,\footnote{The partial transpose transposes a matrix with respect to one subsystem while leaving the other subsystems untouched. For a matrix $M_{ab,a'b'}$, the partial transpose with respect to either the $a$- or the $b$-index amounts to interchanging $a$ and $a'$ or $b$ and $b'$, respectively.}
\begin{equation}
\begin{aligned}
(\tilde{A}^{T_c})_{(bc),(b'c')} = \tilde{A}_{(bc'),(b'c)}.
\end{aligned}
\end{equation}
The partial transpose preserves the trace, i.e. $\Tr(\tilde{A})=\Tr(\tilde{A}^{T_c})$, as well as Hermiticity, but does not, in general, preserve the spectrum. Thus, although $\tilde{A}$ is positive semidefinite, its partial transpose $\tilde{A}^{T_c}$ may have negative eigenvalues, hence may not necessarily be positive semidefinite.

For $N=2$ we can show that \eqref{eq:O2TTR} is positive definite. In the context of multipartite entanglement, the third moment of the partial transpose is known as the Kempe invariant. Originally introduced for pure three-qubit ($N=2$) states \cite{Kempe:1999vk}, it takes the form
\begin{equation}
\begin{aligned}
I_{\text{Kempe}} =
\alpha_{i_1j_1k_1}
\,
\alpha_{i_2j_2k_2}
\,
\alpha_{i_3j_3k_3}
\,
\alpha^*_{i_1j_2k_3}
\,
\alpha^*_{i_2j_3k_1}
\,
\alpha^*_{i_3j_1k_2}
\,,
\end{aligned}
\end{equation}
where $^*$ stands for complex conjugate, and the each index $i_1,i_2,i_3,j_1,j_2,j_3,k_1,k_2,k_3$ runs from $1$ to $N=2$. The Kempe invariant is invariant under local unitary transformations and is defined for complex coefficients $\alpha_{ijk}$ associated with the quantum states. The same expression applies to higher-dimensional $(N > 2)$ subsystems, generalizing the Kempe invariant to three-qudit states \cite{Szalay:2011vxa}.
For normalized pure three-qubit states\footnote{The three-qubit state is normalized such that $\sum_{abc}|\alpha_{abc}|^2=1$.}, the Kempe invariant has a positive lower bound \cite{Osterloh:2008ddl,Bhosale:2012ldd},
\begin{equation}
\begin{aligned}
I_{\text{Kempe}} \geq \frac{2}{9}.
\end{aligned}
\end{equation}
Identifying $\alpha_{abc}=\phi_{abc}/\|\phi\|$, for $\phi\neq0$  
we obtain the corresponding bound on the wheel invariant for $N=2$,
\begin{equation}
\begin{aligned}
\mathcal{O}_2 \geq \frac{2}{9}\|\phi\|^6.
\end{aligned}
\end{equation}
Thus, \textit{the wheel invariant is positive definite for $N=2$}.

For $N>2$, positive definiteness of the wheel invariant is no longer guaranteed by the above argument. In \cite{Lionni:2016ush}, a positivity criterion based on the colored graph representation of tensor invariants is introduced, which provides a sufficient condition for positive semidefiniteness. The wheel invariant does not satisfy this criterion. However, this does not establish the existence of field configurations $\phi$ for which the invariant takes negative values. 

We provide an explicit field configuration for $N=5$ yielding $\mathcal{O}_2<0$ in Appendix~\ref{App:O2CE}, thereby establishing the sign-indefiniteness of the wheel
invariant for $N=5$. Since this field configuration can be extended to any $N>5$ by setting all additional field components to zero, \textit{the wheel invariant is sign-indefinite for $N\geq5$}. Random numerical searches for field configurations with negative values of $\mathcal{O}_2$ for $N=3$ and $N=4$ were unsuccessful. The sign-definiteness of the wheel invariant for these two values of $N$ therefore remains undetermined in our analysis. 

\paragraph{The invariant $\mathcal{O}_3$.}

The invariant $\mathcal{O}_3$ satisfies the positivity criterion of \cite{Lionni:2016ush} and is therefore positive semidefinite. This can also be easily demonstrated using the matrix representation introduced therein. Consider the first term in $\mathcal{O}_3$, denoted by $\mathcal{O}_3^{(1)}$ (the other two terms are related by permutations of the colors). In terms of the Gram matrices defined in (\ref{eq:matABC}) and (\ref{eq:matGGG}), it can be expressed as
\begin{equation} \label{eq:O3ABC}
\mathcal{O}_3^{(1)}
= \Tr\big((A \otimes C)\tilde{B}\big) \geq 0.
\end{equation}
The Kronecker product $\otimes$ of two positive semidefinite matrices is itself positive semidefinite, and the trace of the product of two PSD matrices is nonnegative. The same argument applies to the other two color-permuted terms, establishing the positive semidefiniteness of $\mathcal{O}_3$ for all $N\geq1$.

However, the Gram matrices $A$, $C$ and $\tilde{B}$ are not independent, as they are constructed from the same tensor field. By exploiting the relations between their kernels, \textit{we can strengthen the above result and establish that $\mathcal{O}_3$ is positive definite for all $N\geq1$,} as shown in Appendix \ref{App:O3pos}.

\paragraph{The invariants $\mathcal{O}_4$, $\mathcal{O}_7$, and $\mathcal{O}_8$.}

Next, we consider three invariants belonging to the family of cyclic trace invariants \cite{Carrozza:2026qcf}, which can be expressed solely in terms of the Gram matrices $A$, $B$, and $C$ defined in \eqref{eq:matABC}. The positive semidefiniteness of $\mathcal{O}_4$ was previously established using the criterion in \cite{Lionni:2016ush}, where the matrix representation used below was given. The first terms of $\mathcal{O}_4$ and $\mathcal{O}_7$, as defined in \eqref{eq:SexticInvO} and denoted by $\mathcal{O}_4^{(1)}$ and $\mathcal{O}_7^{(1)}$, respectively, together with the triple-trace invariant $\mathcal{O}_8$, can be written as
\begin{equation}
\begin{aligned} \label{eq:O478C}
\mathcal{O}_{4}^{(1)} 
= \Tr(C^3)
\,,
\qquad 
&& 
\mathcal{O}_{7}^{(1)} 
= \Tr(C)\Tr(C^2), 
\qquad 
&& 
\mathcal{O}_8 
= 
(\Tr(C))^3
\,,
\end{aligned}
\end{equation}
where $C$ is given in \eqref{eq:matABC}. The remaining terms of $\mathcal{O}_4$ and $\mathcal{O}_7$ are colored permutations of the first terms $\mathcal{O}_{4}^{(1)}$ and $\mathcal{O}_{7}^{(1)}$, respectively, and can be expressed analogously in terms of $A$ and $B$ of \eqref{eq:matABC}.

The trace of the Gram matrix $C$ is the squared norm of the tensor field,
\begin{equation} \label{eq:trC}
\begin{aligned}
\Tr(C) = C_{cc} = \phi_{abc}\phi_{abc} = \|\phi\|^2,
\end{aligned}
\end{equation}
and is therefore strictly positive for $\phi\neq0$. Additionally, since $C$ is a Gram matrix, its eigenvalues $\nu_i^C$ are purely real and nonnegative. We can thus write
\begin{equation}
\begin{aligned}
\Tr(C) &= \sum_i \nu_i^C,
\
\qquad
\Tr(C^2) &= \sum_i (\nu_i^C)^2,
\
\qquad 
\Tr(C^3) &= \sum_i (\nu_i^C)^3.
\end{aligned}
\end{equation}
For any nonzero field configuration, $\Tr(C)>0$ implies that at least one eigenvalue $\nu_i^C$ is strictly positive. Therefore, all positive integer powers of $C$ have strictly positive traces. It follows that, for $\phi\neq0$,
\begin{equation}
\begin{aligned}
\mathcal{O}_4^{(1)} &= \Tr(C^3)>0,
\
\qquad
\mathcal{O}_7^{(1)} &= \Tr(C)\Tr(C^2)>0,
\
\qquad
\mathcal{O}_8 &= (\Tr(C))^3 >0. 
\end{aligned}
\end{equation}
The same argument applies to the color-permuted terms involving $A$ and $B$. Hence, \textit{$\mathcal{O}_4$, $\mathcal{O}_7$, and $\mathcal{O}_8$ are all positive definite}. 

Furthermore, the quantitative lower bounds established for the cyclic trace invariants in \cite{Carrozza:2026qcf} yield, in our notation,
\begin{equation}
\mathcal{O}_4 
\geq \frac{1}{N^2}\|\phi\|^6, 
\qquad
\mathcal{O}_7 
\geq \frac{1}{N}\|\phi\|^6,
\qquad
\mathcal{O}_8 
=\|\phi\|^6.
\end{equation}
In Appendix~\ref{App:O4O7Bounds}, we derive these bounds above and show that they are sharp. 

\paragraph{The invariant $\mathcal{O}_5$.}
\textit{
$\mathcal{O}_5$ is sign-indefinite for $N\geq3$}, as demonstrated by the explicit example for $N=3$ presented in Appendix \ref{App:O5CE}, which yields $\mathcal{O}_5=-81$. This example extends to all $N>3$ by setting the additional tensor components to zero. For $N=2$, numerical searches yielded no field configurations for which $\mathcal{O}_5<0$. Its sign-definiteness for $N=2$ remains undetermined in our analysis.\footnote{Numerical minimization of $\mathcal{O}_5$ on the unit sphere using \texttt{NMinimize} in Mathematica yielded values close to zero (of order $10^{-16}$). While this is consistent with positive semidefiniteness of $\mathcal{O}_5$ for $N=2$, it does not constitute a proof.}

\paragraph{The invariant $\mathcal{O}_6$.}
Finally, $\mathcal{O}_6$ can be expressed as
\begin{equation}
\begin{aligned}
\mathcal{O}_6 = \Tr(C) \; T,
\end{aligned}
\end{equation}
where $T$ denotes the quartic tetrahedron invariant, labeled $\mathcal{O}_5$ in (\ref{eq:QuartInv}). Since $\Tr(C)=\|\phi\|^2>0$ for any nonzero field configuration, $\mathcal{O}_6$ inherits the sign-definiteness of $T$ for every $N$. Therefore, since the tetrahedron is sign-indefinite for $N\geq3$ (see Section \ref{sec:QuartBoundPot}), \textit{$\mathcal{O}_6$ is likewise 
sign-indefinite for $N\geq3$}.

\paragraph{Summary.}
The sign-definiteness properties of all 8 interaction invariants 
\eqref{eq:SexticInvO}
are summarized in Table \ref{tab:8Sign}.
\begin{table}[h]
  \centering
    \renewcommand{\arraystretch}{1.5}
  \begin{tabular}{|l|c|c|}
    \hline
    \textbf{Invariant} & \textbf{Alternative form} & \textbf{Sign-definiteness}
    \\ \hline
    $\mathcal{O}_1 \text{ (Prism)}$
    & $\|\sigma\|^2$ & PSD (App.~\ref{App:O1CE}) \\ \hline
    $\mathcal{O}_2 \text{ (Wheel)}$
    & $\Tr\big((\tilde{A}^{T_c})^3\big)$
    & \makecell{
    PD for $N=2$ \cite{Osterloh:2008ddl,Bhosale:2012ldd}\\
    Sign-indefinite for $N\geq5$ (App.~\ref{App:O2CE})
    } \\ \hline
    $\mathcal{O}_3$
    & $\mathcal{O}_3^{(1)}=\Tr\big((A\otimes C)\tilde{B} \big)$
    & PD (Sec.~\ref{sec:phi6BD}) \\ \hline
    $\mathcal{O}_4$
    & $\mathcal{O}_4^{(1)}=\Tr(C^3)$
    & PD \cite{Carrozza:2026qcf}  \\ \hline
    $\mathcal{O}_5$
    & -- & Sign-indefinite for $N\geq3$ (App. \ref{App:O5CE}) \\ \hline
    $\mathcal{O}_6$
    & $\Tr(C) \; T$ & Sign-indefinite for $N\geq3$ (properties of $T$ \cite{Carrozza:2015adg,Klebanov:2018fzb}) \\ \hline
    $\mathcal{O}_7$
    & $\mathcal{O}_7^{(1)}=\Tr(C)\Tr(C^2)$
    & PD \cite{Carrozza:2026qcf} \\ \hline
    $\mathcal{O}_8$
    & $(\Tr(C))^3$ & PD  \\ \hline
  \end{tabular}
  \caption{Sign-(in)definiteness of the 8 interaction invariants of the sextic $O(N)^3$ model for $N\geq2$ (unless specified in the table). The references indicate previous results concerning the sign-(in)definiteness and alternative representations of the invariants, as well as results established in this work. The superscript $(1)$ denotes the first of the three color-permuted terms in an invariant. Analogous expressions hold for the remaining two terms. PD and PSD stand for positive definite and positive semidefinite, respectively.}
  \label{tab:8Sign}
\end{table}
In contrast to the quartic model, the sextic model contains three invariants ($\mathcal{O}_2$, $\mathcal{O}_5$, and $\mathcal{O}_6$)
that are sign-indefinite for sufficiently large $N$. This makes establishing sufficient conditions for boundedness from below of the potential more involved than in the quartic model. However, at fixed points where $\lambda_2=\lambda_5=\lambda_6=0$ and the remaining couplings are nonnegative, the potential is positive semidefinite and therefore bounded from below. If, in addition, at least one of the couplings associated with a positive definite invariant ($\lambda_3$, $\lambda_4$, $\lambda_7$, $\lambda_8$) is strictly positive at such a fixed point, the potential is itself positive definite, i.e. $V(\phi)>0$ for $\phi\neq0$.

Of the 7 distinct fixed points listed in Table \ref{tab:8prism}, only the fixed point $(1,0,6,0,0,0,3,0)$, shared by the optimal and near-optimal scalings, satisfies $\lambda_2=\lambda_5=\lambda_6=0$ simultaneously. At this fixed point, $\lambda_1>0 , \; \lambda_3>0, \; \lambda_7>0$, while all other couplings vanish. Since $\mathcal{O}_1$ is positive semidefinite and $\mathcal{O}_3$ and $\mathcal{O}_7$ are positive definite, the corresponding potential is positive definite and therefore bounded from below. Establishing sufficient conditions for boundedness from below at the remaining fixed points requires further analysis, taking into account the interplay between the sign-definite and sign-indefinite contributions to the potential.

We emphasize that our analysis of the sign-(in)definiteness of the individual interaction invariants is performed at finite $N$. Although we discuss the implications of these sign properties for the fixed points obtained in the large-$N$ limit, we do not fully investigate the boundedness of the potential itself in the limit $N\to\infty$.


\section{Discussion}

In this paper, we investigated three aspects of quartic and sextic field theories. First, we extended the algebraic description of the leading loop-order RG flow of multiscalar theories from $\phi^4$ to $\phi^6$ theory. We then specialized to the $O(N)^3$-symmetric tensor models, investigating large-$N$ scalings beyond and below the optimal scaling and their associated fixed points at small $\epsilon$. Finally, we investigated the boundedness of the interaction potentials, reviewing the known results for the quartic model and deriving new results on the sign-definiteness of the 8 sextic invariants.

To begin with, we demonstrated that the non-associative algebra underlying the leading loop-order RG flow of multiscalar $\phi^4$ theory at finite $N$ \cite{Flodgren:2023lyl,Flodgren:2023tri,Flodgren:2024utm} can be generalized to $\phi^6$ theory. Although the leading nonlinear contributions to the beta functions arise at different loop orders, one loop in the quartic theory and two loops in the sextic theory, they are quadratic in the respective couplings in both cases. This quadratic structure, together with the closure of the space of coupling tensors under perturbative renormalization 
allows us to formulate the leading loop-order RG flow of both theories within the same algebraic framework. In earlier work \cite{Flodgren:2023tri,Flodgren:2024utm}, the algebraic formulation was used to identify large-$N$ scalings. Although the coefficients required for this analysis can also be extracted directly from the beta functions, the algebraic formulation provides a convenient way of organizing them in terms of structure constants.

Next, we used this algebraic framework to investigate the full space of large-$N$ scalings of the quartic and sextic $O(N)^3$-symmetric tensor models, with particular interest in scalings beyond and below the conventional optimal scaling. The resulting polyhedron of scalings, constructed from the $N$-dependence of the structure constants, contains all scalings for which the leading loop-order beta functions remain finite in the large-$N$ limit. Two aspects of particular interest are the unboundedness of the polyhedron and the relation between face codimension and the number of surviving terms. The former establishes that the space of admissible scalings extends indefinitely in certain directions, while the latter provides a lower bound on the number of terms in the leading loop-order beta functions that survive the large-$N$ limit.

Having characterized the polyhedron of scalings for both quartic and sextic $O(N)^3$-symmetric tensor models, we investigated the fixed-point structure associated with its vertices by considering both below-optimal and beyond-optimal scalings. Using the $\epsilon$-expansion, we identified purely real non-Gaussian fixed points and examined their RG stability. The results are summarized in Table \ref{tab:AllSummary} and discussed below. All fixed points in Table \ref{tab:AllSummary} are saddle points of the RG flow, with one exception for each of the two below-optimal scalings of the sextic $O(N)^2$ model, see Appendix~\ref{App:O2}. 
\begin{table}[h]
  \centering
  \renewcommand{\arraystretch}{1.5}
  \begin{tabular}{|c|c|c|c|c|c|}
    \hline
    \multirow{2}{*}{\textbf{Model}}
    & \multirow{2}{*}{\textbf{\# Invariants}}
    & \multicolumn{2}{c|}{\textbf{Below-optimal}}
    & \multicolumn{2}{c|}{\textbf{Beyond-optimal}}
    \\ \cline{3-6}
    & & \makecell{\textbf{\# Vertex}\\ \textbf{scalings}}
      & \makecell{\textbf{\# Fixed}\\ \textbf{points}}
      & \makecell{\textbf{\# Vertex}\\ \textbf{scalings}}
      & \makecell{\textbf{\# Fixed}\\ \textbf{points}}
    \\ \hline
    $\phi^4$ $O(N)^2$ & 2 & 0 & 0 & 1 & 1 \\ \hline
    $\phi^6$ $O(N)^2$ & 3 & 2 & 5 & 1 & 1 \\ \hline
    $\phi^4$ $O(N)^3$ & 5 & 0 & 0 & 39 & 38 \\ \hline
    $\phi^6$ $O(N)^3$ & 8 & 1153 & 151 & 415 & 7 \\ \hline
  \end{tabular}
\caption{Summary of the interaction invariants, vertex scalings,
and fixed points obtained from the leading loop-order beta functions of the matrix and tensor field theories in the large-$N$ limits obtained from the vertex scalings. The beyond-optimal category includes the optimal scaling itself. Only real distinct non-Gaussian fixed points are counted within each category. The fixed points of the $\phi^4$ and $\phi^6$ models are obtained in $d=4-\epsilon$ and $d=3-\epsilon$ dimensions, respectively.}
\label{tab:AllSummary}
\end{table}

For the $O(N)^3$-symmetric $\phi^4$ tensor model, all 39 vertices of the polyhedron correspond to beyond-optimal scalings, 38 of which admit real non-Gaussian fixed points in $d=4-\epsilon$ dimensions. While we recovered the 15 known real non-Gaussian fixed points of the optimal scaling \cite{Jepsen:2023pzm}, all of which have a vanishing tetrahedron coupling, we also identified new fixed points, some of which have a \textit{nonzero tetrahedron coupling}. All 38 distinct real non-Gaussian fixed points are saddle points of the RG flow.

For the $O(N)^3$-symmetric $\phi^6$ tensor model, we obtained a polyhedron with 1568 vertices, of which 1153 correspond to below-optimal scalings and 415 to beyond-optimal scalings. Among the beyond-optimal vertex scalings, only 8 admit real non-Gaussian fixed points in $d=3-\epsilon$ dimensions. These 8 scalings are precisely those for which the scaling exponent of the prism invariant takes its optimal value, $n_{\text{opt}}(1)=3$. Each admits exactly one real non-Gaussian fixed point, yielding 7 distinct fixed points in total, since the optimal scaling and near-optimal scalings both reproduce the fixed point previously obtained in \cite{Jepsen:2023pzm,Fraser-Taliente:2024rql,Gaetan:2026bwm}. We also recover the known prismatic scaling and its associated fixed point, at which all 8 couplings are nonzero \cite{Giombi:2018qgp}. Among the 1153 below-optimal vertex scalings, 837 admit non-Gaussian fixed points, and we obtain a total of 151 distinct real non-Gaussian fixed points. All of these fixed points are saddle points of the RG flow.

Finally, we investigated the question of boundedness of the interaction potentials, focusing on the sign-definiteness of the 8 invariants of the sextic $O(N)^3$-symmetric tensor model. We established the positivity of several invariants using their Gram matrix representations. For other invariants, we demonstrated sign-indefiniteness by constructing explicit examples for which the invariant takes a negative value. Our analysis shows that 4 of the 8 sextic invariants are positive definite, one (the prism) is positive semidefinite, and three are sign-indefinite for sufficiently large $N$ (the wheel for $N\geq5$, and $\mathcal{O}_5$ and $\mathcal{O}_6$ for $N\geq3$), see Table \ref{tab:8Sign}. These results extend previous findings in the literature by establishing stronger positivity properties for some invariants and providing explicit examples for the sign-indefinite cases.

{\textit{Taken together, our results demonstrate that the algebraic description of RG flow extends beyond quartic theories, and that exploring large-$N$ scalings other than the conventional optimal scaling can reveal new non-Gaussian fixed points.}}
The non-optimal scalings provide another avenue in the search for interacting CFTs that are analytically tractable at large $N$. Furthermore, our analysis of the sextic $O(N)^3$ tensor model reveals that 3 of its 8 invariants are sign-indefinite for sufficiently large $N$, highlighting the challenges involved in establishing the boundedness of the interaction potential.

Several directions for future research arise from our results. Regarding the algebraic description of RG flow, it would be interesting to investigate whether a similar formulation exists for fermionic theories. Another direction would be to explore whether the algebraic framework can be extended beyond the leading loop order. 
Studying the algebraic properties of different large-$N$ limits, including the possible emergence of associativity, may also provide insight into the simplifications that occur in these limits.

An important question concerning the non-optimal scalings is whether they remain admissible at higher loop orders. Higher-order contributions to the beta functions may impose additional exponent conditions that further restrict the polyhedron of scalings. It is therefore of interest to determine which of the newly identified fixed points persist when such contributions are included and whether they give rise to interesting CFTs. Identifying which interactions dominate the correlation functions at these fixed points would help characterize the physical properties of the corresponding large-$N$ limits.

The method for determining the polyhedron of scalings is not restricted to the specific tensor models studied here, i.e., bosonic order-3 quartic and sextic tensor models. Natural extensions include field theories with tensors of higher order and models with interactions of different polynomial degrees. Of particular interest are long-range tensor field theories, for which exploring non-optimal large-$N$ scalings may reveal new RG-stable non-Gaussian fixed points.

Finally, our results on the sign-(in)definiteness of the individual sextic invariants provide a starting point for investigating the boundedness of the interaction potential. Deriving inequalities relating the different invariants may provide a systematic means of establishing boundedness of the potential in the presence of several nonzero couplings.

\section*{Acknowledgments}

The AI tools ChatGPT (OpenAI) and Claude (Anthropic) were used during the research process and the preparation of this article for language editing, figure generation (Fig. \ref{fig:PolyEx} only), code generation, searches for examples, refinement of mathematical arguments, and searches for relevant references. All resulting text, mathematical arguments, code, figures, and references were independently reviewed and verified by the authors, who take full responsibility for the scientific content of this article.


\appendix

\section{Non-associativity}
\label{App:NAproof}

The algebras underlying the leading loop-order RG flows of the multiscalar $\phi^4$ and $\phi^6$ theories, (\ref{eq:L4}) and (\ref{eq:L6}), respectively, are in general non-associative. However, associativity may emerge in the large-$N$ limit \cite{Flodgren:2024utm}. To demonstrate non-associativity in the general case, we introduce the associator
\begin{equation}
\begin{aligned}
\{e^k,e^l,e^m\} &
:=  
e^k \diamond (e^l \diamond e^m) - (e^k \diamond e^l) \diamond e^m 
\\
&
= \sum_n e^k \diamond C^{lm}_n e^n - \sum_nC^{kl}_ne^n \diamond e^m \\
&= \sum_{n,p}\bigg( C^{kn}_pC^{lm}_n - C^{kl}_n C^{nm}_p\bigg) e^p
\,.
\end{aligned}
\end{equation}
Since the two terms in parentheses do not necessarily coincide, the associator need not vanish and the algebra is non-associative in general. Demonstrating non-associativity for a particular model requires showing that $\{e^k,e^l,e^m\} \neq 0$ for at least one choice of basis elements in the model. For the $O(N)^2$ matrix model, this was shown in \cite{Flodgren:2024utm}. 

Let us specialize to the quartic theory \eqref{eq:L4} and expand the associator using the product
\begin{equation}
\begin{aligned}
(e^k \diamond e^l)_{ABCD} = \frac{1}{8}\sum_{\substack{\text{perms } \\ ABCD}}
e^k_{ABEF}
\, 
e^l_{EFCD}. 
\end{aligned}
\end{equation}
Then, the associator is
\begin{equation}
\begin{aligned}
\{e^k,e^l,e^m\}_{ABCD} &= e^k_{ABEF} \diamond (e^l \diamond e^m)_{EFCD} - (e^k \diamond e^l)_{ABEF} \diamond e^m_{EFCD} \\
&= \frac{1}{8^2}\sum_{\substack{\text{perms } \\ ABCD}}\ \bigg( \sum_{\substack{\text{perms } \\ EFCD}}  e^k_{ABEF}
\,
e^l_{EFGH}
\, 
e^m_{GHCD} -   \sum_{\substack{\text{perms } \\ ABGH}}e^k_{ABEF}
\,
e^l_{EFGH}
\, e^m_{GHCD} \bigg). \\
\end{aligned}
\end{equation}
The two terms in the parentheses need not coincide, since they involve sums over different permutations of the multi-indices. An analogous expansion can be performed for the sextic theory \eqref{eq:L6}, for which the associator is given by 
\begin{equation}
\begin{aligned}
\{e^k,e^l,e^m\}_{ABCDEF} &= e^k_{ABCGHJ} \diamond (e^l \diamond e^m)_{GHJDEF} - (e^k \diamond e^l)_{ABCGHJ} \diamond e^m_{GHJDEF} \\
&= \frac{1}{108^2}\sum_{\substack{\text{perms } \\ ABCDEF}}\ \bigg( \sum_{\substack{\text{perms } \\ GHJDEF}}  e^k_{ABCGHJ}
\, e^l_{GHJPQR}
\, e^m_{PQRDEF} \\
&-   \sum_{\substack{\text{perms } \\ ABCPQR}}e^k_{ABCGHJ}
\, e^l_{GHJPQR}
\, e^m_{PQRDEF} \bigg). \\
\end{aligned}
\end{equation}

\section{$O(N)^2$ $\phi^6$ matrix model}\label{App:O2}

The three vertices $\big(n(1),n(2),n(3)\big)$ of the polyhedron in Figure \ref{fig:polyTOT} are
\begin{equation}
\begin{aligned}
(4,3,2), \quad && (2,3,2), \quad && (2,2,2).
\end{aligned}
\end{equation}
The first corresponds to the optimal scaling, while the other two are below-optimal. Under the optimal scaling, we recover the non-Gaussian fixed point 
$
(\Lambda_1, \Lambda_2, \Lambda_3)=\big(\frac{295}{3},-18,1\big)$ in $d=3-\epsilon$ dimensions obtained in \cite{Jepsen:2020czw,Jepsen:2023pzm}. Each of the two below-optimal scalings admits three non-Gaussian fixed points, one of which, $(\frac{1}{8},0,0)$, is shared by both scalings. The fixed points obtained under all three scalings are listed in Table \ref{tab:polyFPS}.
\begin{table}[h]
  \centering
  \renewcommand{\arraystretch}{1.5}    
  \begin{tabular}{|c|c|c|}
    \hline
\textbf{Vertex} &   $\boldsymbol{\big(n(1),n(2),n(3)\big)}$
& 
\textbf{Fixed points }$\boldsymbol{(\Lambda_1, \Lambda_2, \Lambda_3)}$
\\ \hline
Optimal & (4,3,2) & \textcolor{magenta}{$\big(\frac{295}{3},-18,1\big)$}  \\ \hline
Below-optimal
  &   (2,3,2) & $\big((\textcolor{magenta}{0,-18,1)},(\frac{1}{8},0,0),\textcolor{magenta}{(\frac{1}{8},-10,1)}\big)$  \\ \hline
Below-optimal
  &   (2,2,2) & $\big(\textcolor{magenta}{(0,0,1)},(\frac{1}{8},0,0),\textcolor{magenta}{(\frac{1}{8},0,1)}\big)$  \\ \hline
      \end{tabular}
  \caption{Fixed points of the three vertex scalings of the sextic $O(N)^2$ matrix model. All fixed point values are to be multiplied by an overall factor of $1280\pi^2\epsilon$. Fixed points in \textcolor{magenta}{magenta} are exclusive to one scaling.} 
  \label{tab:polyFPS}
\end{table}

Two of the fixed points obtained under the below-optimal scaling $(2,3,2)$ agree with those found in \cite{Jepsen:2020czw}, namely the $O(N^2)$ vector model fixed point $\big(\frac{1}{8},0,0\big)$ and the IR-stable fixed point $\big(\frac{1}{8},-10,1\big)$. The fixed point $(0,-18,1)$ is a saddle point. Similarly, for the other below-optimal $(2,2,2)$ scaling, one of the fixed points is the vector model fixed point $\big(\frac{1}{8}, 0, 0\big)$, while the fixed point $(0,0,1)$ was previously obtained in \cite{Kapoor:2021lrr}. The remaining fixed point $\big(\frac{1}{8},0,1\big)$ is IR stable. Thus, each of the two below-optimal scalings admits an IR-stable non-Gaussian fixed point. The stability matrix eigenvalues at these two points are $(2\epsilon,2\epsilon,2\epsilon)$. All fixed points except for $\big(\frac{1}{8},-10,1\big)$ and $\big(\frac{1}{8},0,1\big)$ are saddle points. 

\section{$O(N)^3$ $\phi^4$ theory}

\subsection{Large-$N$ limits and fixed points}

The fixed points of the quartic model in $d=4-\epsilon$ dimensions are listed in Tables \ref{tab:QuartVeFPList1} and \ref{tab:QuartVeFPList2}. 
\begin{table}[H]
  \centering
  \begin{tabular}{|c|c|c|}
    \hline
    \textbf{Vertex}
    & $\boldsymbol{\big(n(1), \dots, n(5)\big)}$ & \textbf{Fixed points }$\boldsymbol{(\Lambda_1, \dots, \Lambda_5)}$ 
    \\ \hline  
  V1 & (4,3,2,3,5) & (-3,0,1,0,0) \\ \hline
  V2 & (4,2,3,3,5) & (-3,1,0,0,0) \\ \hline
 \makecell{V3 \\(Near-opt.)} & (3,2,2,2,4) & \makecell{(0,1,0,0,0), (0,0,1,0,0), (0,0,0,1,0), \textcolor{magenta}{(-3,1,1,1,12)},\\ \textcolor{magenta}{(-2,0,1,1,4)}, \textcolor{magenta}{(-2,1,0,1,4)}, \textcolor{magenta}{(-2,1,1,0,4)}, \textcolor{magenta}{(-2,1,1,1,12)},\\ (-1,0,0,1,0), (-1,0,1,0,0), \textcolor{magenta}{(-1,0,1,1,4)}, (-1,1,0,0,0),\\ \textcolor{magenta}{(-1,1,0,1,4)}, \textcolor{magenta}{(-1,1,1,0,4)}, (1,0,0,0,0)} \\ \hline
  V4 & (3,2,2,4,4) & \makecell{(0,0,1,0,0), (0,1,0,0,0), \textcolor{magenta}{(-2,1,1,4,4)}, (-1,0,1,0,0), \\ (-1,1,0,0,0), \textcolor{magenta}{(-1,1,1,4,4)},(1,0,0,0,0)} \\ \hline
  V5 & (4,2,3,5,5) & (-3,1,0,0,0) \\ \hline  
  V6 & (4,3,2,5,5) & (-3,0,1,0,0) \\ \hline  
  V7 & (4,3,3,2,5) & (-3,0,0,1,0) \\ \hline   
  V8 & (4,3,5,2,5) & (-3,0,0,1,0) \\ \hline   
  V9 & (3,2,4,2,4) & \makecell{(0,0,0,1,0), (0,1,0,0,0), \textcolor{magenta}{(-2,1,4,1,4)}, (-1,0,0,1,0), \\ (-1,1,0,0,0), \textcolor{magenta}{(-1,1,4,1,4)}, (1,0,0,0,0)} \\ \hline     
  V10 & (4,2,5,3,5) & (-3,1,0,0,0) \\ \hline   
  V11 & (4,2,5,3,3) & (-3,1,0,0,0) \\ \hline   
  V12 & (4,3,5,2,3) & (-3,0,0,1,0) \\ \hline   
  V13 & (3,2,5,3,3) & (1,0,0,0,0), (0,1,0,0,0), (-1,1,0,0,0) \\ \hline   
  V14 & (3,3,5,2,3) & (1,0,0,0,0), (0,0,0,1,0), (-1,0,0,1,0) \\ \hline   
  V15 & (3,2,4,2,$\frac{5}{2}$) & \makecell{(0,0,0,1,0), (0,1,0,0,0), \textcolor{magenta}{(-2,1,4,1,0)}, (-1,0,0,1,0), \\ (-1,1,0,0,0), \textcolor{magenta}{(-1,1,4,1,0)}, (1,0,0,0,0)} \\ \hline   
  V16 & (4,5,2,3,5) & (-3,0,1,0,0) \\ \hline   
  V17 & (4,5,3,2,5) & (-3,0,0,1,0) \\ \hline   
  V18 & (3,4,2,2,4) & \makecell{ (0,0,0,1,0), (0,0,1,0,0), \textcolor{magenta}{(-2,4,1,1,4)}, (-1,0,0,1,0), \\ (-1,0,1,0,0), \textcolor{magenta}{(-1,4,1,1,4)}, (1,0,0,0,0)} \\ \hline   
  V19 & (4,5,5,2,3) & (-3,0,0,1,0) \\ \hline   
  V20 & (3,5,5,2,3) & (1,0,0,0,0), (0,0,0,1,0), (-1,0,0,1,0) \\ \hline   
  V21 & (4,2,3,3,2) & (-3,1,0,0,0) \\ \hline   
  V22 & (4,3,2,3,2) & (-3,0,1,0,0) \\ \hline   
  V23 & (4,3,3,2,2) & (-3,0,0,1,0) \\ \hline   
 \makecell{V24 \\(Optimal)} & (3,2,2,2,$\frac{3}{2}$) & \makecell{(0,1,0,0,0), (0,0,1,0,0), (0,0,0,1,0), \textcolor{magenta}{(-3,1,1,1,0)},\\ \textcolor{magenta}{(-2,0,1,1,0)}, \textcolor{magenta}{(-2,1,0,1,0)}, \textcolor{magenta}{(-2,1,1,0,0)}, \textcolor{magenta}{(-2,1,1,1,0)},\\ (-1,0,0,1,0), (-1,0,1,0,0), \textcolor{magenta}{(-1,0,1,1,0)}, (-1,1,0,0,0),\\ \textcolor{magenta}{(-1,1,0,1,0)}, \textcolor{magenta}{(-1,1,1,0,0)}, (1,0,0,0,0)}  \\ \hline     
  V25 & (5,3,3,3,2) & (0,0,0,0,0) \\ \hline 
  V26 & (3,4,2,2,$\frac{5}{2}$) & \makecell{ (0,0,0,1,0), (0,0,1,0,0), \textcolor{magenta}{(-2,4,1,1,0)}, (-1,0,0,1,0), \\ (-1,0,1,0,0), \textcolor{magenta}{(-1,4,1,1,0)}, (1,0,0,0,0)} \\ \hline 
  \end{tabular}
  \caption{Real fixed points per vertex scaling of the quartic $O(N)^3$ model. All fixed point values are to be multiplied by an overall factor of $48\pi^2\epsilon$. Fixed points in \textcolor{magenta}{magenta} are exclusive to one scaling.}
  \label{tab:QuartVeFPList1}
\end{table}
\begin{table}[H]
  \centering
  \begin{tabular}{|c|c|c|}
    \hline
    \textbf{Vertex}  & $\boldsymbol{\big(n(1), \dots, n(5)\big)}$ & \textbf{Fixed points }$\boldsymbol{(\Lambda_1, \dots, \Lambda_5)}$ 
    \\ \hline  
  V27 & (3,5,3,2,3) & (1,0,0,0,0), (0,0,0,1,0), (-1,0,0,1,0) \\ \hline 
  V28 & (3,5,2,3,3) & (1,0,0,0,0), (0,0,1,0,0), (-1,0,1,0,0) \\ \hline 
  V29 & (4,5,3,2,3) & (-3,0,0,1,0) \\ \hline 
  V30 & (4,5,2,3,3) & (-3,0,1,0,0) \\ \hline 
  V31 & (3,5,2,5,3) & (1,0,0,0,0), (0,0,1,0,0), (-1,0,1,0,0) \\ \hline   
  V32 & (4,5,2,5,3) & (-3,0,1,0,0) \\ \hline 
  V33 & (4,2,5,5,3) & (-3,1,0,0,0) \\ \hline 
  V34 & (3,2,5,5,3) & (1,0,0,0,0), (0,1,0,0,0), (-1,1,0,0,0) \\ \hline 
  V35 & (3,2,2,4,$\frac{5}{2}$) & \makecell{ (0,0,1,0,0), (0,1,0,0,0), \textcolor{magenta}{(-2,1,1,4,0)}, (-1,0,1,0,0), \\ (-1,1,0,0,0), \textcolor{magenta}{(-1,1,1,4,0)}, (1,0,0,0,0) } \\ \hline 
  V36 & (3,3,2,5,3) & (1,0,0,0,0), (0,0,1,0,0), (-1,0,1,0,0) \\ \hline 
  V37 & (3,2,3,5,3) & (1,0,0,0,0), (0,1,0,0,0), (-1,1,0,0,0) \\ \hline 
  V38 & (4,2,3,5,3) & (-3,1,0,0,0) \\ \hline 
  V39 & (4,3,2,5,3) & (-3,0,1,0,0) \\ \hline       
  \end{tabular}
  \caption{Real fixed points per scaling of the quartic 
  $O(N)^3$ 
  model. All fixed point values are to be multiplied by an overall factor of $48\pi^2\epsilon$. Fixed points in \textcolor{magenta}{magenta} are exclusive to one scaling.}
  \label{tab:QuartVeFPList2}
\end{table}

\section{ $O(N)^3$ $\phi^6$ theory}

\subsection{Basis elements of the algebra}\label{App:SexticAlgBase}

For the $O(N)^3$-symmetric sextic model, the symmetric basis elements $e^k_{ABCDEF}$ are constructed analogously to those of the quartic model in \eqref{eq:ONNM_basis}. Each basis element consists of a sum of $s_k$ distinct products of Kronecker deltas with an overall normalization factor $1/s_k$. Since the number of terms can be large, ranging from 15 to 1080, we omit their explicit expressions. The normalization is chosen such that
\begin{equation}
\begin{split}
\lambda_{ABCDEF}\, \phi_A  \phi_B \phi_C  \phi_D  \phi_E  \phi_F=\sum_{k=1}^8 \, \lambda_k
\, e^k_{ABCDEF}\, \phi_A  \phi_B  \phi_C  \phi_D  \phi_E  \phi_F= \sum_{k=1}^8\lambda_k\mathcal{O}_k.
\end{split}
\end{equation}
The normalized basis elements thus satisfy
\begin{equation} \label{eq:ONNM_brel}
\begin{split}
e^k_{ABCDEF}\,  \phi_A  \phi_B  \phi_C  \phi_D  \phi_E  \phi_F &= \mathcal{O}_k
\,.
\end{split}
\end{equation}
The corresponding symmetry factors are
\begin{equation}
s_1 = 360
\,, \quad
s_2 = 120 
\,, \quad
s_3 = 1080 
\,, \quad
s_4 = 360
\,, \quad
s_5 = 1080 
\,, \quad
s_6 = 90 
\,, \quad
s_7 = 270 
\,, \quad
s_8 = 15.
\end{equation}

\subsection{Positivity of invariants}

\subsubsection{$\mathcal{O}_1$ example} \label{App:O1CE}
We show that the prismatic invariant $\mathcal{O}_1(\phi)$, defined in \eqref{eq:SexticInvO} and presented in Figure~\ref{fig:SexticInv}, is positive semidefinite for $N \geq 2$. The following $N=2$ example demonstrates that there are non-zero field configurations for which $\mathcal{O}_1(\phi)=0$. 

For the field configuration
\begin{equation}
\phi_{abc} =
\begin{pmatrix}
\begin{pmatrix} 1 \\ 0 \end{pmatrix} &
\begin{pmatrix} 0 \\ 1 \end{pmatrix} \\[6pt]
\begin{pmatrix} 0 \\ 1 \end{pmatrix} &
\begin{pmatrix} -1 \\ 0 \end{pmatrix}
\end{pmatrix},
\end{equation}
where $a$ and $b$ label the rows and columns of the matrix, respectively, and $c$ labels the components of the column vectors (e.g. $\phi_{221}=-1$), we obtain
\begin{equation}
\begin{aligned}
\| \phi \|^2 =4 
\,,
\quad
&& \sigma_{abc} = 0 
\,,
\quad
&& \mathcal{O}_1=0,
\end{aligned} 
\end{equation}
where $\sigma$ is defined in (\ref{eq:sigma}). Thus, the prism invariant vanishes for a nonzero field configuration, demonstrating that it is not positive definite.

\subsubsection{$\mathcal{O}_2$ example} \label{App:O2CE}

We show that the wheel invariant $\mathcal{O}_2(\phi)$, defined in \eqref{eq:SexticInvO} (see also Figure~\ref{fig:SexticInv}) is sign-indefinite for $N\geq5$.

For $N=5$, consider the following field configuration
\begin{equation}
\begin{aligned}
\phi_{abc} =
\begin{pmatrix}
\begin{pmatrix} 0\\ 1\\ 0\\ 0\\ 0\end{pmatrix} &
\begin{pmatrix}-1\\ 0\\ 0\\ 0\\ 0\end{pmatrix} &
\begin{pmatrix} 0\\ 0\\ 0\\ 0\\ 0\end{pmatrix} &
\begin{pmatrix} 0\\ 0\\ 0\\ 0\\ 0\end{pmatrix} &
\begin{pmatrix} 0\\ 0\\ 0\\ 0\\ 0\end{pmatrix} \\[2ex]
\begin{pmatrix} 0\\ 0\\ 1\\ 0\\ 0\end{pmatrix} &
\begin{pmatrix} 0\\ 0\\ 0\\ 0\\ 0\end{pmatrix} &
\begin{pmatrix}-1\\ 0\\ 0\\ 0\\ 0\end{pmatrix} &
\begin{pmatrix} 0\\ 0\\ 0\\ 0\\ 0\end{pmatrix} &
\begin{pmatrix} 0\\ 0\\ 0\\ 0\\ 0\end{pmatrix} \\[2ex]
\begin{pmatrix} 0\\ 0\\ 0\\ 1\\ 0\end{pmatrix} &
\begin{pmatrix} 0\\ 0\\ 0\\ 0\\ 0\end{pmatrix} &
\begin{pmatrix} 0\\ 0\\ 0\\ 0\\ 0\end{pmatrix} &
\begin{pmatrix}-1\\ 0\\ 0\\ 0\\ 0\end{pmatrix} &
\begin{pmatrix} 0\\ 0\\ 0\\ 0\\ 0\end{pmatrix} \\[2ex]
\begin{pmatrix} 0\\ 0\\ 0\\ 0\\ 0\end{pmatrix} &
\begin{pmatrix} 0\\ 0\\ 1\\ 0\\ 0\end{pmatrix} &
\begin{pmatrix} 0\\ -1\\ 0\\ 0\\ 0\end{pmatrix} &
\begin{pmatrix} 0\\ 0\\ 0\\ 0\\ 0\end{pmatrix} &
\begin{pmatrix} 0\\ 0\\ 0\\ 0\\ 0\end{pmatrix} \\[2ex]
\begin{pmatrix} 0\\ 0\\ 0\\ 0\\ 0\end{pmatrix} &
\begin{pmatrix} 0\\ 0\\ 0\\ 1\\ 0\end{pmatrix} &
\begin{pmatrix} 0\\ 0\\ 0\\ 0\\ 0\end{pmatrix} &
\begin{pmatrix} 0\\ -1\\ 0\\ 0\\ 0\end{pmatrix} &
\begin{pmatrix} 0\\ 0\\ 0\\ 0\\ 0\end{pmatrix}
\end{pmatrix}.
\end{aligned} 
\label{eq:O2ce}
\end{equation}
Evaluating the wheel invariant for this field configuration yields $\mathcal{O}_2(\phi)=-2<0$. By setting all additional tensor components to zero, this example extends to higher values of $N$.

\subsubsection{$\mathcal{O}_3$ positivity} 
\label{App:O3pos}

In Section \ref{sec:phi6BD}, we established that $\mathcal{O}_3$ is positive semidefinite. However, as advertised there, we can be more precise and show that it is in fact positive definite. To establish positive definiteness, it suffices to show that $\mathcal{O}_3^{(1)}$ 
\eqref{eq:posdefO3goal}, i.e. the first term of $\mathcal{O}_3$, satisfies 
\begin{equation}
\label{eq:posdefO3goal}
\mathcal{O}_3^{(1)}(\phi) = 0 
\qquad 
\Longleftrightarrow
\qquad
\phi=0.
\end{equation}

First, let us define the $N \times N$ matrix slices $X_b$ of the tensor field $\phi_{abc}$ as
\begin{equation}
\label{eq:Xphi}
(X_b)_{ac} = \phi_{abc}.
\end{equation}
There are $N$ matrix slices $X_b$ since $b=1,\dots,N$. By construction, each matrix $X_b$ contains the components of the tensor field $\phi_{abc}$ for a fixed value of $b$. Hence, $\phi=0$ if and only if $X_b=0$ for every $b$. Establishing the positive definiteness of $\mathcal{O}_3^{(1)}$ is therefore equivalent to showing that 
\begin{equation}
\mathcal{O}_3^{(1)}(\phi) = 0 
\qquad 
\Longleftrightarrow
\qquad
X_b=0, \quad \forall b.
\end{equation}

Recall that  $\mathcal{O}_3^{(1)}$ can be expressed in terms of the three Gram matrices $A$, $C$ and $\tilde{B}$, defined in (\ref{eq:matABC}) and (\ref{eq:matGGG}), as \eqref{eq:O3ABC}
\begin{equation}
\mathcal{O}_3^{(1)} = \Tr\big((A \otimes C)\tilde{B}\big) 
\geq 0.
\end{equation}
Since all three Gram matrices $A$, $C$ and $\tilde{B}$ are constructed from the same tensor field $\phi_{abc}$, they are not independent. In particular, their kernels are related, a property that we will exploit to establish positive definiteness.
Using their definitions in (\ref{eq:matABC}) and (\ref{eq:matGGG}), we can express $A$, $C$, and $\tilde{B}$ in terms of $X_b$ as
\begin{equation}
\label{eq:ACX}
A_{aa'} = \sum_{b=1}^N (X_b X_b^T)_{aa'}, 
\qquad 
C_{cc'} = \sum_{b=1}^N (X_b^T X_b)_{cc'},
\qquad(X_b)
\tilde{B}_{(ac),(a'c')} = \sum_{b=1}^{N}(X_b)_{ac}(X_b)_{a'c'}.
\end{equation}
Using the above expression 
for $\tilde{B}$, $\mathcal{O}_3^{(1)}$ can be expressed as
\begin{equation}
\label{eq:O31inXAC}
\mathcal{O}_3^{(1)} = \sum_{b=1}^N \Tr(X_b^T A X_b C).
\end{equation}

Since $A$ and $C$ are real symmetric matrices, the spectral theorem ensures that each admits a spectral decomposition in terms of an orthogonal matrix and a diagonal matrix containing its eigenvalues. Explicitly, for $A$ we have
\begin{equation}
\label{eq:AUD}
\begin{aligned}
A 
= U D_A U^T, 
\qquad
D_A 
= \operatorname{diag}(\nu_1^A,\dots,\nu_N^A),
\end{aligned}
\end{equation}
where $U$ is an orthogonal matrix satisfying $U^TU=\mathbb{I}$. Since $A$ is positive semidefinite, all its eigenvalues are nonnegative, i.e. $\nu_i^A \geq 0$, and its positive semidefinite square root is given by
\begin{equation}
\label{eq:sqrtAprop}
\begin{aligned}
A^{1/2} 
= U D_A^{1/2} U^T, 
\qquad 
D_A^{1/2} 
= \operatorname{diag}
\big(\sqrt{\nu_1^A},\dots,\sqrt{\nu_N^A}\big)
\,,
\end{aligned}
\end{equation}
with the same eigenvector matrix $U$ as in \eqref{eq:AUD}. The matrix $A^{1/2}$ is symmetric, $(A^{1/2})^T=A^{1/2}$, and satisfies $A^{1/2}A^{1/2}=A$. The positive semidefinite square root of $C$ is defined analogously. The matrices $A$ and $A^{1/2}$ share the same eigenvectors, and an eigenvalue of $A$ is zero if and only if the corresponding eigenvalue of $A^{1/2}$ is zero, i.e. $\nu_i^A=0 \Longleftrightarrow \sqrt{\nu_i^A}=0$. The same holds for $C$ and $C^{1/2}$. Consequently, their respective kernels and images coincide,
\begin{equation}
\label{eq:kerim}
\begin{aligned}
\ker(A^{1/2}) &= \ker(A), 
&\qquad \ker(C^{1/2}) &= \ker(C), \\
\operatorname{im}(A^{1/2}) &= \operatorname{im}(A),
&\qquad \operatorname{im}(C^{1/2}) &= \operatorname{im}(C).
\end{aligned}
\end{equation}

Using these square roots and the cyclicity of the trace, we can rewrite $\mathcal{O}_3^{(1)}$ in \eqref{eq:O31inXAC} as
\begin{equation}
\mathcal{O}_3^{(1)} = \sum_{b=1}^N 
\Tr(C^{1/2}X_b^TA^{1/2}A^{1/2}X_bC^{1/2}).
\end{equation}
This expression can be written as a sum of squared Frobenius norms\footnote{The Frobenius norm of a real matrix $M$ is $\| M\|_F=\sqrt{\Tr(M^TM)}$.},
\begin{equation}
\label{eq:CXAsqrtPSD}
\begin{aligned}
&\sum_{b=1}^N
\Tr(C^{1/2}X_b^TA^{1/2}A^{1/2}X_bC^{1/2}) = \sum_{b=1}^N 
\|A^{1/2}X_bC^{1/2}\|_F^2 \geq 0,
\end{aligned}
\end{equation}
which provides an alternative demonstration that $\mathcal{O}_3^{(1)}$ is positive semidefinite. Furthermore, since each term in the sum \eqref{eq:CXAsqrtPSD} is nonnegative, we have
\begin{equation}
\label{eq:O3zeroequivAXCzero}
\mathcal{O}_3^{(1)}(\phi) = 0 
\qquad 
\Longleftrightarrow
\qquad A^{1/2}X_bC^{1/2}=0
\,,
\quad \forall b.
\end{equation}
Now, in the following, using the properties (\eqref{eq:kerim} and more derived below) of the kernels and images of $A$ and $C$, we will 
establish the implication
\begin{equation}
\label{eq:implication}
A^{1/2}X_bC^{1/2}=0
\,,
\quad 
\forall b
\qquad \Longrightarrow \qquad X_b=0 
\,,
\quad \forall b.
\end{equation}

Using the expressions \eqref{eq:ACX}, we can establish that the kernels of $A$ and $C$ are contained in the kernels of $X_b^T$ and $X_b$, for every $b$, as follows. Let $u \in \ker(A)$ and $v \in \ker(C)$. Then
\begin{equation}
\begin{aligned}
0 = u^T A u = \sum_{b=1}^N \|X_b^T u\|^2 
&
\qquad 
\Longrightarrow
\qquad 
X_b^Tu=0 
\,,
\quad \forall b, 
\\
0 = v^T C v = \sum_{b=1}^N \|X_b v\|^2 
&
\qquad 
\Longrightarrow 
\qquad
X_b v=0 
\,,
\quad \forall b,
\end{aligned}
\end{equation}
This establishes the kernel inclusions
\begin{equation}
\label{eq:ker1}
\ker(A) 
\subseteq \bigcap_{b'} \ker(X_{b'}^T)
\subseteq \ker(X_b^T) 
\qquad 
\text{and}
\qquad
\ker(C) 
\subseteq \bigcap_{b'} \ker(X_{b'})
\subseteq \ker(X_b),
\qquad \forall b.
\end{equation}
Taking the orthogonal complements of these kernel inclusions and using the identity $\ker(M^T)^\perp=\operatorname{im}(M)$ for a real matrix $M$, together with $A$ and $C$ being symmetric, we obtain
\begin{equation}\label{eq:im1}
\operatorname{im}(X_b)\subseteq\operatorname{im}(A),
\qquad
\operatorname{im}(X_b^T)\subseteq\operatorname{im}(C),
\end{equation}
for every $b$.

Let us now consider $A^{1/2}X_bC^{1/2}=0$ in order to show \eqref{eq:implication}. We have that, for an arbitrary vector $w \in \mathbb{R}^N$, 
\begin{equation}
\label{eq:kerAXCw}
\begin{aligned}
&A^{1/2} X_bC^{1/2}w=0 
\qquad
\Longleftrightarrow
\qquad X_bC^{1/2}w
\; 
\in
\; 
\ker(A^{1/2})
 = 
\ker(A)
\,,
\end{aligned}
\end{equation} 
where we also used \eqref{eq:kerim}. Additionally, by (\ref{eq:im1}),
\begin{equation}
\label{eq:imAXCw}
X_b(C^{1/2}w)
\; \in
\;
\operatorname{im}(X_b)
\;
\subseteq
\;
\operatorname{im}(A)
\,.
\end{equation}
Combining the two relations \eqref{eq:kerAXCw} and \eqref{eq:imAXCw} yields
\begin{equation}
X_bC^{1/2}w
\;
\in
\;
\ker(A)
\;
\cap
\;
\operatorname{im}(A).
\end{equation}
Since $A$ is symmetric, its kernel and image are orthogonal complements: $\ker(A)\cap\operatorname{im}(A)=\{0\}$. Therefore, it follows that $X_bC^{1/2}w=0$ for every $w\in\mathbb{R}^N$, which implies $X_bC^{1/2}=0$, and in turn,  
\begin{equation}
X_bC^{1/2}=0 
\quad 
\Longrightarrow
\quad 
\operatorname{im}(C^{1/2})\subseteq\ker(X_b).
\end{equation}

Now it remains to eliminate the factor $C^{1/2}$ from 
$X_bC^{1/2}=0$
in order to establish \eqref{eq:implication}. 
Since $\operatorname{im}(C^{1/2})=\operatorname{im}(C)$
\eqref{eq:kerim}
we obtain
\begin{equation}
\operatorname{im}(C)\subseteq\ker(X_b).
\end{equation}
Moreover, from (\ref{eq:ker1}) we know that $\ker(C)\subseteq\ker(X_b)$. Thus, both the kernel and the image of $C$ are contained in the kernel of $X_b$. Since $C$ is also symmetric, we similarly have the orthogonal decomposition $\mathbb{R}^N=\ker(C)\oplus\operatorname{im}(C)$. Consequently, any vector $v\in\mathbb{R}^N$ can be uniquely decomposed into two orthogonal components, $v=v_{\ker}+v_{\operatorname{im}}$, where
\begin{equation}
\begin{aligned}
v_{\ker}
\;
\in
\;
\ker(C)
\;
\subseteq
\;
\ker(X_b), 
\qquad
v_{\operatorname{im}}
\;
\in
\;
\operatorname{im}(C)
\;
\subseteq
\;
\ker(X_b).
\end{aligned}
\end{equation}
It follows that
\begin{equation}
X_bv=X_bv_{\ker}+X_bv_{\operatorname{im}}=0.
\end{equation}
Since $v$ is an arbitrary vector in $\mathbb{R}^N$, we conclude that
\begin{equation}
\ker(X_b)=\mathbb{R}^N,
\end{equation}
which implies $X_b=0$ for every $b$.

Finally, recalling \eqref{eq:Xphi}, we have established the equivalences
\begin{equation}
\label{eq:O31zeroequivphi0}
\begin{aligned}
\mathcal{O}_3^{(1)}(\phi)=0
&
\quad \Longleftrightarrow
\quad
A^{1/2}X_bC^{1/2}=0
\,,
\qquad \forall b \\
&
\quad \Longleftrightarrow
\quad 
X_b=0
\,,
\qquad \forall b \\
&
\quad 
\Longleftrightarrow
\quad 
\phi=0.
\end{aligned}
\end{equation}
Together with the positive semidefiniteness of $\mathcal{O}_3^{(1)}$, as shown in \eqref{eq:CXAsqrtPSD}, this establishes that
\begin{equation}
\mathcal{O}_3^{(1)}(\phi)>0
\,,
\qquad \forall\,\phi\neq0.
\end{equation}
The same argument applies to the remaining two terms of $\mathcal{O}_3$ by permutation of the color indices. We therefore conclude that $\mathcal{O}_3$ is \textit{positive definite} for all $N\geq1$.

\subsubsection{$\mathcal{O}_4$ and $\mathcal{O}_7$ quantitative bounds}
\label{App:O4O7Bounds}

The invariants $\mathcal{O}_4$, $\mathcal{O}_7$, and $\mathcal{O}_8$ (see \eqref{eq:SexticInvO} and Figure~\ref{fig:SexticInv}) were shown to be positive definite in Section~\ref{sec:phi6BD}. These three invariants belong to the family of cyclic tensor invariants, for which quantitative lower bounds were established in
\cite{Carrozza:2026qcf} using Hölder's inequality. Following the derivation in \cite{Carrozza:2026qcf}, we obtain the corresponding lower bounds for $\mathcal{O}_4$ and $\mathcal{O}_7$ in our normalization and explicitly demonstrate that both bounds can be saturated simultaneously. For $\mathcal{O}_8$, we obtain its exact expression in terms of the norm of the tensor field.

Hölder's inequality states that for two sequences of real or complex numbers $(x_1,\dots,x_N)$ and $(y_1,\dots,y_N)$,
\begin{equation}
\label{eq:Holder}
\begin{split}
\sum_{i=1}^N |x_i y_i| \leq \bigg( \sum_{i=1}^N |x_i|^p \bigg)^{1/p}  \bigg( \sum_{i=1}^N |y_i|^q \bigg)^{1/q},
\end{split}
\end{equation}
where $p,q\in(1,\infty)$ are conjugate exponents satisfying
\begin{equation}
\begin{split}
\frac{1}{p} + \frac{1}{q} = 1.
\end{split}
\end{equation}
For $p=q=2$, Hölder's inequality reduces to the Cauchy--Schwarz inequality.

Recall that $\mathcal{O}_4^{(1)}$ and $\mathcal{O}_7^{(1)}$,
as well as the invariant $\mathcal{O}_8$, can be expressed in terms of the $N\times N$ Gram matrix $C$, as given in (\ref{eq:O478C}). Since $C$ is positive semidefinite, its eigenvalues $\nu_i^C$ are nonnegative, and we have
\begin{equation} \label{eq:trcp}
\Tr(C^p) = \sum_{i=1}^N (\nu_i^C)^p.
\end{equation}
Applying Hölder's inequality \eqref{eq:Holder} to the sequences $x_i=\nu_i^C$ and $y_i=1$, with conjugate exponents $p>1$ and $q=p/(p-1)$, yields
\begin{equation}
\label{eq:holderapplied}
\sum_{i=1}^N \nu_i^C
\leq
\bigg(\sum_{i=1}^N (\nu_i^C)^p\bigg)^{1/p}
N^{(p-1)/p}.
\end{equation}
Raising both sides to the power $p$ and expressing the sums of eigenvalues in terms of traces in \eqref{eq:holderapplied}, we obtain
\begin{equation} \label{eq:Hold1}
\Tr(C^p) \geq \frac{1}{N^{p-1}}(\Tr(C))^p.
\end{equation}
This is the lower bound obtained in \cite{Carrozza:2026qcf}, 
with the normalization of the tensor field restored.

For the term $\mathcal{O}_4^{(1)}=\Tr(C^3)$, setting $p=3$ immediately yields
\begin{equation}
\mathcal{O}_4^{(1)}
\geq \frac{1}{N^2}(\Tr(C))^3.
\end{equation}
For the term $\mathcal{O}_7^{(1)}=\Tr(C)\Tr(C^2)$, setting $p=2$ and multiplying both sides of (\ref{eq:Hold1}) by the nonnegative factor $\Tr(C)$ yields
\begin{equation}
\mathcal{O}_7^{(1)}
\geq \frac{1}{N}(\Tr(C))^3.
\end{equation}
Since $A$, $B$, and $C$ are positive semidefinite and satisfy $\Tr(A)=\Tr(B)=\Tr(C)=\|\phi\|^2$, the same inequalities hold for each of the three color-permuted terms in the respective invariants. Taking the average over these terms preserves the lower bounds, giving
\begin{equation} \label{eq:O4O7end}
\begin{split}
\mathcal{O}_4 
\geq \frac{1}{N^2}\mathcal{O}_8, 
\qquad
\mathcal{O}_7 
\geq \frac{1}{N}\mathcal{O}_8,
\end{split}
\end{equation}
where we have used $\mathcal{O}_8=\|\phi\|^6$.

Both lower bounds are sharp, therefore the coefficients on the right-hand sides of the inequalities cannot be increased. To establish sharpness, it suffices to identify a nonzero field configuration that saturates each bound. The configuration $\phi_{abc}=v\delta_{ab}\delta_{bc}$, with $v\neq0$, yields $A=B=C=v^2\mathbb{I}_N$, where $\mathbb{I}_N$ is the $N \times N$ identity matrix,  simultaneously saturates both bounds in (\ref{eq:O4O7end}).

\subsubsection{$\mathcal{O}_5$ example} 
\label{App:O5CE}

We show that the invariant $\mathcal{O}_5(\phi)$, defined in \eqref{eq:SexticInvO} and presented in Figure~\ref{fig:SexticInv}, is sign-indefinite for $N\geq 3$.

For $N=3$, consider the following field configuration
\begin{equation}
\begin{aligned}
\phi_{abc} =
\begin{pmatrix}
\begin{pmatrix}-1\\ 1\\ -1\end{pmatrix} &
\begin{pmatrix} 0\\ 1\\ 1\end{pmatrix} &
\begin{pmatrix}-1\\ -1\\ 0\end{pmatrix} \\[2ex]
\begin{pmatrix}-1\\ -1\\ 0\end{pmatrix} &
\begin{pmatrix}-1\\ 0\\ -1\end{pmatrix} &
\begin{pmatrix} 1\\ -1\\ -1\end{pmatrix} \\[2ex]
\begin{pmatrix} 0\\ -1\\ -1\end{pmatrix} &
\begin{pmatrix} 1\\ 1\\ -1\end{pmatrix} &
\begin{pmatrix} 1\\ 0\\ 1\end{pmatrix}
\end{pmatrix}.
\end{aligned} 
\label{eq:O5ce}
\end{equation}
Evaluating the invariant for this field configuration yields $\mathcal{O}_5(\phi)=-81<0$. By setting all additional tensor components to zero, this example extends to higher values of $N$.

\newpage
\bibliography{PapersBeyondOpt}{}
\bibliographystyle{ieeetr}

\end{document}